\documentclass[lettersize,journal]{IEEEtran}
\usepackage{amsmath,amsfonts}
\usepackage{algorithmic}
\usepackage{algorithm}
\usepackage{array}
\usepackage[caption=false,font=normalsize,labelfont=sf,textfont=sf]{subfig}
\usepackage[colorlinks,urlcolor=blue,linkcolor=blue,citecolor=blue]{hyperref}
\usepackage{textcomp}
\usepackage{stfloats}
\usepackage{url}
\usepackage{verbatim}
\usepackage{graphicx}
\usepackage{cite}
\usepackage{svg}
\usepackage{multirow}
\usepackage{balance}

\usepackage{xcolor}

\newcommand{\cb}{\color{black}}

\begin{document}

\title{World Model-based Control Communication Co-design for Multi-Loop WNCSs}


\author{Zeinab Askari Donbeh, Mehdi Monemi, and Mehdi Rasti  

\thanks{Z. Askari Donbeh, M. Monemi, and M. Rasti are with the Centre for Wireless Communications, University of Oulu, Finland (e-mail: \{zeinab.askaridonbeh; mehdi.monemi; mehdi.rasti\}@oulu.fi).}
\thanks{This work was supported by the University of Oulu and the Research Council of Finland, Profi6 336449.}}




\maketitle

\begin{abstract}
Accurate state estimation is essential for reliable feedback control in multi-loop wireless networked control systems (WNCSs), where delayed sensor updates increase uncertainty and degrade control performance. Ensuring timely updates requires coordinating sensor scheduling, which determines transmission opportunities, with receive beamforming and transmit power, which govern transmission reliability under multi-user interference. Joint optimization is therefore crucial to ensure that scheduled updates can be reliably delivered, limiting estimation error growth across competing control loops. Accordingly, we jointly optimize these variables to minimize long-term age of information (AoI)-dependent state estimation error under finite-blocklength stabilizability rate and estimation accuracy constraints. We formulate the resulting mixed-integer non-convex stochastic problem as a constrained Markov decision process and propose a world model-based deep reinforcement learning (WMDRL) framework to solve it. The framework combines action-level constraint enforcement with augmented-Lagrangian constraint handling and optimizes policies over imagined latent trajectories, propagating delayed estimation costs to earlier decisions. Simulation results show that WMDRL reduces state-estimation error by a factor of approximately six to seven relative to SAC-Lag and by about 86\% relative to AO+FP, while satisfying the prescribed safety budget. Furthermore, WMDRL maintains strong performance on unseen sensor placements and varying cell geometries without retraining, demonstrating its robustness and scalability.
\end{abstract}


\section{Introduction}\label{intro}

\IEEEPARstart{T}{he} evolution toward sixth-generation (6G) wireless networks is expected to support large-scale cyber-physical systems, including industrial automation, smart grids, and autonomous transportation, where sensing, communication, and control share limited radio resources~\cite{Fang_SCCC, jia2026goal}. In multi-loop wireless networked control systems (WNCSs), sensors transmit plant-state measurements to a remote controller, whose actuation decisions depend on the accuracy of the state estimates~\cite{khan2026goal}. Maintaining this accuracy over time is essential for reliable feedback control. However, resource limitations and interference among simultaneous transmissions prevent all sensors from being reliably served simultaneously. The resulting increase in the age of information (AoI) allows estimation uncertainty to accumulate through the plant dynamics, potentially growing rapidly for unstable systems. Heterogeneous plant dynamics mean that identical AoI values can have different estimation consequences, motivating direct minimization of cumulative state-estimation error. Therefore, jointly optimizing sensor scheduling, receive beamforming, and transmit power allocation integrates the temporal effects of communication decisions on future estimation errors with interference-induced coupling among control loops. This formulation connects long-term state estimation performance with physical-layer decisions governing concurrent sensor transmissions. Solving this problem is challenging: binary scheduling introduces $2^L$ possible schedules for $L$ sensors, while interference couples the power and beamforming variables non-convexly. Furthermore, each scheduling decision changes the subsequent AoI evolution and estimation costs until another update arrives. These interacting temporal and resource-allocation dependencies yield a mixed-integer non-convex stochastic problem where per-slot optimization does not  achieve the minimum cumulative estimation error. 

These challenges have motivated deep reinforcement learning (DRL)-based approaches for communication control co-design~\cite{pang_DRL_WNCS, tran_DRL_WNCS}. Model-free reinforcement learning (MFRL) learns a policy directly from environment interactions, whereas model-based reinforcement learning (MBRL) introduces a predictive dynamics model to improve sample efficiency. Nevertheless, their application to the considered joint scheduling, beamforming, and power-allocation problem remains limited by two main challenges:
\begin{enumerate}
    \item \textbf{Interaction inefficiency:}
    MFRL requires extensive environment interaction to explore the hybrid discrete--continuous action space formed by the scheduling, beamforming, and power-allocation variables. In WNCSs, exploratory decisions are applied to physical control processes, and repeatedly deprioritizing an unstable loop may significantly increase its AoI and estimation error. MBRL can reduce the interaction burden, but multi-step prediction based on high-dimensional and stochastic wireless observations is susceptible to model-error accumulation over long rollouts.

    \item \textbf{Delayed credit assignment:}
    The long-term state estimation error is determined by a sequence of communication decisions rather than by the instantaneous action alone. Through the AoI dynamics, a scheduling decision can influence the estimation error several time steps later. MFRL methods are short-sighted, i.e., they estimate such delayed effects from sampled experiences and bootstrapped immediate returns, which can lead to high-variance policy updates in large hybrid action spaces. Conventional MBRL provides predictive planning, but its effective horizon is limited by accumulated model error. Therefore, both paradigms face the temporal credit assignment problem~\cite{creditassignment}, i.e., attributing a delayed system-level cost to the earlier actions that caused it.
\end{enumerate}

These limitations motivate a decision framework that can reason over future communication control dynamics while reducing direct interaction with the physical plants. To this end, \emph{world-model}-based learning~\cite{Grigis_1, Grigis_2} provides a suitable framework. A world model learns a compact latent representation of the environment dynamics from buffered experience and subsequently optimizes the policy through imagined latent trajectories. Learning in a latent space is particularly useful in wireless systems because it allows the model to focus on task-relevant temporal structure rather than reproducing all stochastic variations of the raw channel observations. Moreover, imagined rollouts enable policy improvement without requiring an equivalent number of new interactions with the physical control systems.
More importantly, the learned latent dynamics are differentiable. Hence, the return accumulated along an imagined trajectory can be backpropagated through the predicted latent states to the actions that generated them. This provides a direct mechanism for assigning delayed AoI-dependent state estimation errors to earlier scheduling, beamforming, and power allocation decisions. Furthermore, bootstrapping the imagined return with a learned value function extends the effective planning horizon beyond the finite rollout length, while allowing the imagination horizon to remain sufficiently short to limit the accumulation of model prediction errors. These properties make world model-based learning particularly well suited to long-term communication control co-design in multi-loop WNCSs.

\subsection{Related Work}\label{re_work}

The literature relevant to this work can be broadly classified into two directions: \emph{communication control co-design for WNCSs} and \emph{world model-based reinforcement learning}.

\subsubsection{Communication Control Co-Design}
A growing body of work has investigated the joint design of wireless communication and control policies for networked control systems. In~\cite{ayan2024fh}, joint uplink and downlink scheduling for multiple control loops over a wireless star network was formulated as a finite-horizon optimization problem, where a centralized scheduler minimizes the expected normalized mean-squared estimation error under Gilbert-Elliott packet losses. The work in~\cite{cao2025goal} considered a WNCS with heterogeneous sensors monitoring an unstable plant and formulated joint scheduling and event-triggered control as a constrained Markov decision process (CMDP) that minimizes the state-violation probability under an average action cost constraint.
Learning-based co-design has also received considerable attention. In~\cite{zhao2024dl}, a deep-learning framework was developed for a single-loop model-unknown nonlinear WNCS by jointly training a recurrent neural network state estimator, a twin delayed deep deterministic-based controller, and a deep Q-network scheduler. For multi-loop WNCSs,~\cite{zhang2026jecs} proposed a three-stage DRL framework in which a shared estimator and controller are first trained at the subsystem level and subsequently combined with a transformer-based centralized scheduler for allocating limited communication resources. The work in~\cite{reyhan2025safe} addressed power minimization in a multi-sensor WNCS under finite-blocklength transmission. It relates the peak-AoI violation probability to control system timing requirements and solves the resulting resource allocation problem using multi-agent deep Q-learning.

\subsubsection{World Model-Based Learning}
World models provide an alternative paradigm in which an agent learns a compact latent representation of the environment dynamics and improves its policy through imagined trajectories. PlaNet~\cite{ref_planet} introduced latent-space planning using learned dynamics, while DreamerV2~\cite{hafner2021dreamerv2} developed a recurrent state-space model (RSSM) and trained the actor and critic entirely from imagined latent rollouts. DreamerV3~\cite{hafner2023dreamerv3} further improved robustness across tasks and reward scales through scale-insensitive learning objectives and stabilized latent model training.
World-model-based methods have subsequently been extended to constrained and safety-critical decision-making. SafeDreamer~\cite{huang2024safedreamer} augments the latent dynamics with cost prediction and a cost critic and employs a Lagrangian mechanism to optimize reward while satisfying safety constraints. More recently, world model concepts have been introduced into wireless network optimization. In~\cite{wang2025dmwm}, a dual-mind world model combining latent dynamics with logic-based reasoning was developed for AoI-aware scheduling in millimeter wave vehicle-to-everything networks. The work in~\cite{wang2026wmcdt} employed an RSSM-based causal digital twin for goal-oriented semantic communication, where imagined trajectories were used for counterfactual information valuation and policy optimization. A decentralized world model architecture was further considered in~\cite{liu2025dwmro} for joint beamforming and power-splitting optimization in satellite-terrestrial heterogeneous networks.

These studies demonstrate the potential of learning-based communication control co-design and world model-based optimization. However, existing WNCS approaches typically optimize only a subset of the communication and control variables or rely mainly on model-free interaction. Meanwhile, current world model-based wireless studies primarily address communication-centric objectives, such as AoI, semantic efficiency, and physical-layer resource allocation.
\emph{ Consequently, the joint optimization of binary sensor scheduling, receive beamforming, and transmit power for multi-loop WNCSs under AoI-dependent state estimation and stabilizability constraints remains largely unexplored.} Moreover, existing model-free approaches require substantial environment interaction and address delayed action effects only through short sampled trajectories. This motivates a unified world model framework that can jointly capture the communication control dynamics and support long-term constrained policy optimization.

\subsection{Motivation and Contributions}\label{motiv}


Minimizing long-term state-estimation error is essential in multi-loop WNCSs because the effectiveness of feedback control depends on the accuracy of the state estimates available at the controller. Without fresh measurements, disturbances accumulate through the plant dynamics, potentially causing rapid uncertainty growth in unstable systems. Consequently, a communication decision affects not only the instantaneous estimation accuracy but also future errors until subsequent updates arrive. Moreover, heterogeneous plant dynamics imply that identical AoI values can correspond to substantially different estimation errors, motivating direct optimization of cumulative state estimation performance.
Addressing this objective is challenging because temporal coupling must be considered jointly with binary scheduling, continuous transmit powers, and receive beamformers coupled through multi-user interference. 
Previous studies investigate estimation-aware scheduling
\cite{ayan2024fh} and joint scheduling and event-triggered
control \cite{cao2025goal}. However, neither study jointly
optimizes sensor scheduling, receive beamforming, and transmit
power to account for their coupled effects on state-estimation
performance. Moreover, these approaches do not employ
long-term imagination to optimize policies over imagined
trajectories and propagate delayed estimation costs to
earlier communication decisions.
Furthermore, incorporating all three decisions introduces a combinatorial scheduling space and non-convex resource allocation within a sequential optimization problem. Per-slot optimization therefore cannot generally capture the full consequences of current decisions, while learning these consequences through model-free interaction can require substantial experience. To address these challenges, we develop a world model-based constrained reinforcement learning framework that optimizes policies over imagined trajectories and propagates delayed estimation costs to earlier communication decisions. The main contributions are summarized as follows:

\begin{itemize}
\item We address the lack of joint sensor scheduling, receive beamforming, and transmit power optimization with long-term imagination by developing a unified framework that accounts for their coupled and delayed effects on state estimation performance. The formulation captures both the temporal coupling between current transmission decisions and future AoI-dependent estimation errors and the spatial coupling among competing control loops through multi-user interference. By jointly incorporating these dependencies with finite-blocklength stabilizability-rate and estimation-accuracy constraints, it brings long-term control performance and physical-layer feasibility into a unified optimization framework. We cast this mixed discrete-continuous sequential decision problem as a constrained Markov decision process.\cb


\item We propose a constraint handling approach that embeds scheduling feasibility, transmit power limits, and beamformer normalization into the actor mappings, while addressing stabilizability-rate and state-estimation constraints through a trajectory-level augmented-Lagrangian objective. This separation reduces the burden on the
learning algorithm while preserving explicit control over long-term
feasibility.

\item We develop a world model-based safe reinforcement learning algorithm that learns compact latent dynamics together with reward and safety cost models. The policy is optimized over imagined latent trajectories, allowing the agent to reuse past interactions more efficiently and to propagate delayed AoI-dependent estimation and safety costs back to earlier communication decisions. This design improves both sample efficiency and long-horizon credit assignment.

\item Simulation results show that WMDRL reduces state-estimation error by about six to seven times relative to SAC-Lag and by about 86\% relative to AO+FP, while satisfying the prescribed safety budget. Evaluations on 20 unseen sensor placements and cell radii ranging from 30 to 70~m demonstrate generalization without retraining. Furthermore, as the number of control loops increases from four to eight, WMDRL shows slower growth in state-estimation error than SAC-Lag while remaining within the safety budget.
\end{itemize}

\subsubsection*{\textbf{Paper Organization}}
The remainder of this paper is organized as follows.
Section~II presents the system model and formulates the joint scheduling,
beamforming, and power allocation problem.
Section~III develops the proposed world model-based constrained
reinforcement learning framework.
Section~IV presents the simulation setup and evaluates the performance
of the proposed method. Finally, Section~V concludes the paper.

\section{System Model and Assumptions}
This paper considers a single-cell wireless network supporting multiple control systems. In the considered architecture, the state of each control system is periodically measured by its associated sensor and transmitted over a shared wireless channel to a central control agent located at the base station (BS). Each sensor is equipped with a single transmit antenna, while the BS is equipped with $M$ receive antennas. To support the simultaneous transmission of state information from multiple sensors, the BS employs space-division multiple access (SDMA). Due to limited wireless resources, however, not all sensors can be scheduled in every time slot, and their quality-of-service (QoS) requirements may not be simultaneously satisfied. Based on the successfully received state information, the central control agent computes the corresponding control actions to regulate the system dynamics and ensure the stability of the control systems.

\subsection{Data Transmission Model}\label{trans_mod}
To characterize the scheduling decisions, we define the binary scheduling
indicator vector as $\boldsymbol{\delta}[t] \in \{0,1\}^{L}$, where
$l \in \mathbb{L} = \{1,\ldots,L\}$ denotes the index of the control system
and $t \in \{1,\ldots,T\}$ denotes the time-slot index. The vector
$\boldsymbol{\delta}[t]$ specifies the transmission status of all sensors at
time slot $t$. In particular, the scheduling indicator of the $l$-th sensor,
$\delta_l[t]$, is defined as:
\begin{equation}
\label{indicator}
\delta_{l}[t] =
\begin{cases}
    1, & \text{if the $l$-th sensor transmits at time slot $t$} , \\
    0, & \text{otherwise}.
\end{cases}
\end{equation}

Under this setup, the aggregate signal received at the BS from the sensors is expressed as $\mathbf{y}^{\mathsf{s}}[t]
=
\sum_{l=1}^{L}
\delta_{l}[t]\mathbf{h}_{l}[t]\sqrt{P_{l}[t]}s_{l}[t]
+
\mathbf{n}^{\mathsf{s}},$
where $\mathbf{h}_{l}[t] \in \mathbb{C}^{M\times 1}$ denotes the channel
vector from the $l$-th sensor to the BS,
$\mathbf{n}^{\mathsf{s}} \sim
\mathcal{CN}\!\left(\mathbf{0},\sigma^{2}\mathbf{I}\right)$ denotes the
additive white Gaussian noise (AWGN),
$P_{l}[t]$ denotes the transmit power of the $l$-th sensor, and
$s_{l}[t]$ denotes its transmitted signal at time slot $t$.
To recover the signal transmitted by the $l$-th sensor, the BS applies a
receive beamforming vector
$\mathbf{w}_{l}[t]\in\mathbb{C}^{M\times 1}$.
Accordingly, the beamformed signal associated with the $l$-th sensor,
denoted by $y^{\mathsf{s}}_{l}[t]$, is given by:
\begin{equation}
\label{ys}
\begin{aligned}
y^{\mathsf{s}}_{l}[t] = & \delta_{l}[t]\mathbf{w}^{\mathsf{H}}_{l}[t]\mathbf{h}_{l}[t]\sqrt{P_{l}[t]}s_{l}[t] \\
&+ \sum_{j=1,j\neq l}^{L}\delta_{j}[t] \mathbf{w}^{\mathsf{H}}_{l}[t]\mathbf{h}_{j}[t]\sqrt{P_{j}[t]}s_{j}[t] + \mathrm{n}^{\mathsf{s}}. 
\end{aligned}
\end{equation}
Considering \eqref{indicator} and \eqref{ys} the signal-to-interference-plus-noise ratio (SINR) of the $l$-th sensor is formulated as:
\begin{equation}
\label{SINR}
\Gamma_{l}[t] = \dfrac{\delta_{l}[t]p_{l}[t]\left| \mathbf{w}^{\mathsf{H}}_{l}[t]\mathbf{h}_{l}[t] \right|^{2} }{\sigma^{2} + \sum\limits_{j=1, j\neq l}^{L} \delta_{j}[t] p_{j}[t]\left| \mathbf{w}^{\mathsf{H}}_{l}[t]\mathbf{h}_{j}[t]\right|^{2} }.
\end{equation}
Hence, the channel capacity between the $l$-th sensor and the control agent is determined as: $\mathcal{C}_{l}[t] = \log_{2}\left( 1 + \Gamma_{l}[t]\right)$.

Since the packet sizes in control applications are generally short, Shannon’s capacity theorem becomes inadequate for accurately characterizing the reliability performance of short-packet transmissions. Therefore, the achievable rate of the communication link between the sensor and the control agent is characterized using the finite blocklength capacity framework, given as:
\begin{equation}
   \label{URLLC-common}
   \mathcal{R}_{l}[t] = \dfrac{\mathcal{B}_{l}}{N_{\mathsf{s}}}\mathcal{C}_{l}[t] - \delta_{l}[t]\sqrt{\dfrac{\mathcal{B}_{l}\mathcal{V}_{l}}{\left( N_{\mathsf{s}}\right)^{2}} + \dfrac{\mathcal{W}_{l}}{N_{\mathsf{s}}}}Q^{-1}\left( \varepsilon_{l}\right),
\end{equation}
where $ \mathcal{B}_{l} $, $ N_{\mathsf{s}} $, $ \mathcal{V}_{l} $, $ \mathcal{W}_{l} $, and $ \varepsilon_{l} $ represent the blocklength,  the number of system states, the channel dispersion, the rate dispersion, and the decoding error probabilities of the $ l $-th sensor, respectively. 
Furthermore, owing to the high SINR conditions expected in 6G networks, it is assumed that $\mathcal{V}_{l} = \mathcal{V}_{l} \approx \left(\log_{2}e\right)^{2}$ and $\mathcal{W}_{l} = \mathcal{W}_{l} = \frac{\left(\log_{2}e\right)^{2}}{2}$, as adopted in \cite{R3C}.

\subsection{Control Model}\label{cont_mod}
In this paper, each control system is described as a discrete-time linear stochastic process governed by the following state-space equations:
\begin{subequations}
\begin{align}
 &\mathbf{x}_{l}[t+1] = \mathbf{A}_{l}\mathbf{x}_{l}[t] + \mathbf{B}_{l}\mathbf{u}_{l}[t] + \mathbf{n}^{\mathsf{c}}_{l}[t], \label{Dsys}\\
 &\mathbf{y}^{\mathsf{c}}_{l}[t] = \mathbf{C}_{l}\mathbf{x}_{l}[t], \label{measure}
\end{align}
\end{subequations}
where $\mathbf{A}_{l} \in \mathbb{R}^{N_{\mathsf{s}} \times N_{\mathsf{s}}}$, $\mathbf{B}_{l} \in \mathbb{R}^{N_{\mathsf{s}} \times N_{\mathsf{i}}}$, and $\mathbf{C}_{l} \in \mathbb{R}^{N_{\mathsf{s}} \times N_{\mathsf{s}}}$ correspond to the state, input, and output matrices of control system $l$, respectively, where $N_{\mathsf{i}}$ denotes the number control inputs. In addition, $\mathbf{x}_{l}[t] \in \mathbb{R}^{N_{\mathsf{s}} \times 1}$ is the state vector, $\mathbf{u}_{l}[t] \in \mathbb{R}^{N_{\mathsf{i}} \times 1}$ is the control action vector, and $\mathbf{y}^{\mathsf{c}}_{l}[t]$ denotes the sensor measurement. The disturbance term $\mathbf{n}^{\mathsf{c}}_{l}[t] \in \mathbb{R}^{N_{\mathsf{s}} \times 1}$ is modeled as additive white Gaussian noise (AWGN) with zero mean and covariance matrix $\mathbf{\Theta}_{l} \in \mathbb{R}^{N_{\mathsf{s}} \times N_{\mathsf{s}}}$, i.e.,
$
\mathbf{n}^{\mathsf{c}}_{l}[t] \sim \mathcal{N}\left(0, \mathbf{\Theta}_{l}\right).
$
For analytical convenience, the control system is assumed to be fully measurable, such that $\mathbf{C}_{l} = \mathbf{I}^{N_{\mathsf{s}} \times N_{\mathsf{s}}}$ for all $l$, where $\mathbf{I}$ denotes the identity matrix. Under this assumption, \eqref{measure} can be omitted in the subsequent analysis. Furthermore, both $\mathbf{A}_{l}$ and $\mathbf{B}_{l}$ are assumed to be full-rank, and the pair $(\mathbf{A}_{l}, \mathbf{B}_{l})$ is assumed to be controllable, thereby guaranteeing the controllability of the overall control system and facilitating the attainment of the desired control objectives.

\subsection{State Estimation of the Control Systems}\label{est_mod}
After acquiring the state information from all control systems, the central control agent computes the corresponding control commands to regulate and stabilize the overall system dynamics. The effectiveness of these control actions critically depends on the accuracy of the state estimates available at the central control agent. Accordingly, the state estimator for the $l$-th control system is formulated as follows:
\begin{equation}
\label{State-Xk+1}
\widehat{\mathbf{x}_{l}}[t+1] =
\begin{cases}
    \mathbf{A}_{l}\mathbf{x}_{l}[t] + \mathbf{B}_{l}\mathbf{u}_{l}[t], & \text{if } \delta_{l}[t] = 1, \\
    \mathbf{A}_{l}\widehat{\mathbf{x}_{l}}[t] + \mathbf{B}_{l}\mathbf{u}_{l}[t], & \text{otherwise.}
\end{cases}
\end{equation}
Based on \eqref{Dsys} and \eqref{State-Xk+1}, the state estimation error corresponding to the $l$-th control system is defined as 
$\mathbf{e}_{l}[t+1] = \mathbf{x}_{l}[t+1] - \widehat{\mathbf{x}}_{l}[t+1]$. Accordingly, the estimation error can be defined as:
\begin{equation}
\label{state-error}
\mathbf{e}_{l}[t+1] =
\begin{cases}
    \mathbf{n}^{\mathsf{c}}_{l}[t], & \text{if } \delta_{l}[t] = 1, \\
    \mathbf{A}_{l}\mathbf{e}_{l}[t] + \mathbf{n}^{\mathsf{c}}_{l}[t], & \text{otherwise}.
\end{cases}
\end{equation}
Subsequently, the information freshness associated with the $l$-th sensor at the control agent is characterized by the Age of Information (AoI), denoted by $\Delta_{l}[t+1]$. Accordingly, the AoI evolution for each control system is updated as follows:
\begin{equation}
\label{AoI-update}
\Delta_{l}[t+1] =
\begin{cases}
    1, & \text{if } \delta_{l}[t] = 1, \\
    \Delta_{l}[t] + 1, & \text{otherwise.}
\end{cases}
\end{equation}
Based on the obtained AoI metric, the corresponding state estimation error can be demonstrated as follows:
\begin{equation}
\label{AoI-error}
	\mathbf{e}_{l}[t+1] =\sum_{i=1}^{\Delta_{l}[t+1]}\mathbf{A}_{l}^{i-1}\mathbf{n}^{\mathsf{c}}_{l}[t+1-i]. 					
\end{equation}
Finally, the mean squared AoI-driven state estimation error for each control system is computed as:
\begin{equation}
\label{MSE-error}
	\mathrm{MSE}\left( \mathbf{E}_{l}[t+1]\right) =\sum_{i=1}^{\Delta_{l}[t+1]}\mathrm{Tr}\left(  \mathbf{A}_{l}^{i-1} \mathbf{\Theta}_{l}  \left( \mathbf{A}_{l}^{\top}\right) ^{i-1}\right) .	
\end{equation}
One of the main objectives of this work is to establish an effective integration between the communication and control systems. In the proposed wireless based control system, the AoI, denoted by $\Delta_{l}[t+1]$, and the scheduling indicator, denoted by $\delta_{l}[t]$, act as the principal coupling variables between these two domains. As indicated in \eqref{AoI-update}, when the $l$-th sensor is scheduled to transmit its state information at time slot $t$ (i.e., $\delta_{l}[t]=1$), the corresponding AoI value $\Delta_{l}[t+1]$ is reset to one. This, in turn, reduces the mean squared error (MSE), $\mathrm{MSE}\left(\mathbf{E}_{l}[t+1]\right)$, in \eqref{MSE-error} for the associated control system. In contrast, when the sensor is not scheduled for transmission (i.e., $\delta_{l}[t]=0$), the AoI increases, leading to a degradation in the state estimation performance and consequently a higher $\mathrm{MSE}\left(\mathbf{E}_{l}[t+1]\right)$. Therefore, the scheduling decision at each time step has a direct impact on the accuracy of the state estimation process.

\subsection{Problem Formulation}\label{problem}
The primary objective of this paper is to minimize $\mathrm{MSE}\!\left(\mathbf{E}_{l}[t+1]\right)$ 
for all control systems at the central control agent over a finite time horizon of length $T$. 
As shown in \eqref{AoI-update} and \eqref{MSE-error}, this performance metric depends on the sensor scheduling policy. 
In turn, the scheduling decisions are closely coupled with the receive beamforming design and transmit power allocation. 
In particular, by jointly optimizing the receive beamforming vectors and the transmit powers of the sensors, the inter-sensor interference arising from simultaneous transmissions can be effectively mitigated, thereby enabling a larger number of sensors to be scheduled concurrently within each time slot. 
Accordingly, the considered objective is achieved through the joint optimization of the receive beamforming vector $\mathbf{w}_{l}[t]$, transmit power $p_{l}[t]$, and scheduling variable $\delta_{l}[t]$. 
The resulting optimization problem is formulated as follows:
\begin{subequations}
\begin{align}
\mathcal{P}1:\min_{\substack{\mathbf{w}_{l}[t], P_{l}[t],\\ \delta_{l}[t]}}&~~~ \sum_{t=1}^{T}\sum_{l=1}^{L} \sum_{i=1}^{\Delta_{l}[t+1]}\mathrm{Tr}\left(  \mathbf{A}_{l}^{i-1} \mathbf{\Theta}_{l}  \left( \mathbf{A}_{l}^{\top}\right) ^{i-1}\right) \label{SEE-minimization}\\
{\rm s.t.}~~~& \delta_{l}[t] P_{l}[t] \leq P_{l}^{\mathsf{max}}, \forall l\in \mathbb{L}, \label{eq:constraint1} \\
& \left|\left| \mathbf{w}_{l}[t] \right|\right|_{2}^{2} =\delta_{l}[t], \forall l\in \mathbb{L}, \label{eq:constraint2} \\
& \mathcal{R}_{l}[t] \geq \delta_{l}[t] \log _{2}\left| \det (\mathbf{A}_{l}) \right|, \forall l\in \mathbb{L}, \label{eq:constraint3} \\
& \mathrm{MSE}\left(\mathbf{E}_{l}[t+1]\right) \leq \mathbf{e}_{l}^{\mathsf{th}}, \forall l\in \mathbb{L}, \label{eq:constraint4} \\
& \delta_{l}[t] \in \left\lbrace 0, 1 \right\rbrace,\; \forall l\in \mathbb{L}. \label{eq:constraint5}
\end{align}
\end{subequations}
In the formulated optimization problem, constraint \eqref{eq:constraint1} 
ensures that the transmit power of the $l$-th sensor does not 
exceed its maximum available power budget, denoted by 
$P_{l}^{\mathsf{max}}$. Constraint \eqref{eq:constraint2} imposes a 
unit-norm condition on the receive beamforming vector associated with 
each scheduled sensor, i.e., the squared $\ell_{2}$-norm of the 
beamforming vector is constrained to unity. This normalization prevents 
arbitrary scaling of the receive beamformer while enabling effective 
interference suppression and desired signal combining.
Constraint \eqref{eq:constraint3} imposes the minimum transmission-rate 
requirement necessary for the asymptotic stabilizability of each control 
system, given by:
$
\mathcal{R}_{l}[t] \geq \log_{2}\left|\det(\mathbf{A})\right|
$ \cite{Fang_SCCC}.
Accordingly, a scheduled sensor must achieve a transmission rate no 
smaller than the minimum rate required to preserve the stabilizability 
of the corresponding control system. Moreover, constraint 
\eqref{eq:constraint4} ensures that the state estimation error of each 
control system remains below a prescribed threshold, thereby maintaining 
the required estimation accuracy for reliable closed-loop control. 
Finally, constraint \eqref{eq:constraint5} enforces the binary nature of 
the scheduling variable, i.e., $\delta_l[t]\in\{0,1\}$, indicating 
whether the $l$-th sensor is scheduled for transmission at time slot $t$.

\section{Solution Method}\label{solution}
\subsection{Overview}\label{overview}
Problem $\mathcal{P}1$ is a mixed-integer non-convex stochastic 
optimization problem in which the binary scheduling variables 
$\delta_l[t]$, receive beamforming vectors $\mathbf{w}_l[t]$, and 
transmit power variables $p_l[t]$ are tightly coupled. In particular, 
the scheduling decision $\delta_l[t]$ directly affects the SINR in 
\eqref{SINR} and, consequently, the finite blocklength transmission 
rate in \eqref{URLLC-common}, which determines whether the 
stabilizability requirement in \eqref{eq:constraint3} is satisfied. 
Meanwhile, $\delta_l[t]$ governs the evolution of the AoI in 
\eqref{AoI-update}, which, in turn, directly affects the state 
estimation error and the long-term objective in 
\eqref{SEE-minimization}. Such cross-layer coupling, together with 
three additional structural challenges, namely, the exponentially 
large scheduling space of size $2^L$, the non-convexity arising from 
the coupled beamforming and power-control variables in \eqref{SINR}, 
and the requirement to minimize the long-term state estimation error 
over the considered time horizon, renders conventional optimization 
approaches computationally prohibitive for real-time implementation.
To address these challenges, we propose a world model-based deep 
reinforcement learning (WMDRL) framework built upon the SafeDreamer 
architecture \cite{huang2024safedreamer}. The proposed agent learns a parametric world model 
from replay buffer data to capture the stochastic latent dynamics of 
the joint communication control system, including the temporal 
evolution of the wireless channels, AoI, and state estimation error. 
Based on the learned latent dynamics, the policy is optimized through 
imagined trajectories generated by the world model, thereby reducing 
the need for repeated interactions with the actual environment. 
Specifically, the proposed framework jointly optimizes sensor 
scheduling, receive beamforming, and transmit power allocation within 
the learned latent environment to minimize the long-term state 
estimation error while satisfying the underlying communication and 
control requirements.

\subsection{State, Action, and Reward Formulation}

\subsubsection{State Space}
At each time slot $t$, the central control agent constructs the observation 
vector $\mathbf{o}[t] \in \mathbb{R}^{L(4+2M)}$ by aggregating the following 
features associated with each sensor $l \in \mathbb{L}$:
\begin{align}
    \mathbf{o}[t] = \Big[&\Delta_l[t],\ \mathrm{MSE}\left(\mathbf{E}_{l}[t]\right),\ 
    \Re\{\mathbf{h}_l[t]\}, \nonumber\\
    &\ \Im\{\mathbf{h}_l[t]\},\ \|\mathbf{h}_l[t]\|^2,\ \Gamma_l[t-1]\Big]_{l=1}^{L},
    \label{eq:obs}
\end{align}
where $\Delta_l[t]$ and $\mathrm{MSE}(E_l[t])$ characterize the 
control-layer status of the $l$-th sensor. The complex channel vector 
$\mathbf{h}_l[t]$, represented by its real and imaginary components, 
$\Re\{\mathbf{h}_l[t]\}$ and $\Im\{\mathbf{h}_l[t]\}$, respectively, 
preserves the spatial amplitude and phase information required for 
receive beamforming optimization. In addition, $\|\mathbf{h}_l[t]\|^2$ 
and $\Gamma_l[t-1]$ characterize the instantaneous channel strength 
and the previously observed link-quality/interference condition, 
respectively. Collectively, the observation vector in \eqref{eq:obs} 
captures the relevant communication- and control-layer states required 
by the proposed learning framework.

\subsubsection{Action Space}
At each time slot $t$, the action selected by the agent is formed by 
concatenating three components corresponding to the optimization variables 
in problem $\mathcal{P}1$:
\begin{equation}
    \mathbf{a}[t] = \Big[\boldsymbol{\delta}[t],\ 
    \mathrm{vec}\big(\mathbf{W}[t]\big),\ 
    \mathbf{p}[t]\Big] \in \mathbb{R}^{L + 2LM + L},
    \label{eq:action}
\end{equation}
where $\mathrm{vec}(\mathbf{W}[t]) \in \mathbb{R}^{2LM}$ denotes the vector obtained by column-wise stacking the real and imaginary components of all receive beamforming vectors.

\subsubsection{Reward Function}
The reward function is designed to align the agent's learning objective 
with the optimization objective of problem $\mathcal{P}1$, while penalizing 
violations of constraints~\eqref{eq:constraint3} and~\eqref{eq:constraint4} 
through an augmented Lagrangian formulation. Specifically, at each time 
slot $t$, the immediate reward is defined as the negative aggregate 
AoI-driven state estimation error across all control systems:
\begin{equation}
    r[t] = -\sum_{l=1}^{L}
    \sum_{i=1}^{\Delta_{l}[t+1]}
    \mathrm{Tr}\!\left(
        \mathbf{A}_{l}^{i-1}\,\boldsymbol{\Theta}_{l}\,
        \left(\mathbf{A}_{l}^{\top}\right)^{i-1}
    \right).
    \label{eq:reward_primary}
\end{equation}
Accordingly, maximizing the expected cumulative discounted return, $J_r(\pi) = \mathbb{E}_{\pi}\left[ \sum_{t=1}^{T}\gamma^{t-1}r[t]\right] $ drives the policy toward minimizing the long-term AoI-induced state estimation error, thereby aligning the reinforcement learning objective with the control-theoretic objective in~\eqref{SEE-minimization}. In this formulation, $\pi$ represents the policy and $\gamma$ is the discount factor,

\subsection{Constraint Handling}\label{sec:constraint}
The constraints in problem $\mathcal{P}1$ exhibit different structural 
characteristics and, therefore, need not be handled through a unified 
mechanism. Accordingly, constraints~\eqref{eq:constraint1}-\eqref{eq:constraint5} 
are partitioned into two categories according to whether they impose 
instantaneous restrictions on the action at each time slot or trajectory-level 
requirements induced by the policy. Each category is then addressed using 
a mechanism tailored to its underlying structure.

\subsubsection{Action Level Constraints}\label{sec:structural}
Constraints~\eqref{eq:constraint1}, \eqref{eq:constraint2}, 
and~\eqref{eq:constraint5} impose instantaneous restrictions directly 
on the action variables and are decoupled across time slots. These 
constraints are independent of the trajectory history and can therefore 
be enforced at the action generation stage. Rather than incorporating 
their violations into the reward or cost functions, we guarantee 
feasibility by embedding the corresponding constraint sets directly 
into the output mappings of the actor network. Specifically, each actor 
head produces an unconstrained real-valued output, which is subsequently 
mapped onto the feasible set associated with the corresponding action 
variable through either a differentiable transformation or a 
straight-through differentiable approximation. Consequently, 
constraints~\eqref{eq:constraint1}, \eqref{eq:constraint2}, 
and~\eqref{eq:constraint5} are satisfied by construction at every 
time slot.

\paragraph{Binary Scheduling Indicator \eqref{eq:constraint5}}
For each sensor $l$, the scheduling head generates a pair of logits,
$\boldsymbol{\varphi}^{\delta}_{l}[t]
=
[\varphi^{\delta}_{l,0}[t],\varphi^{\delta}_{l,1}[t]]^{\top}$,
corresponding to the two possible scheduling decisions, where $k=1$
indicates that the sensor is scheduled for transmission and $k=0$
indicates that it remains silent. These logits parameterize a binary
categorical distribution over the scheduling variable $\delta_l[t]$,
from which a discrete sample is generated using the Gumbel-max trick
as follows:
\begin{equation}
\delta_{l}[t]=\operatorname*{arg\,max}_{k\in\{0,1\}}
\big[\varphi^{\delta}_{l,k}[t]+g_{l,k}[t]\big],
\; g_{l,k}[t]\overset{\mathrm{i.i.d.}}{\sim}\mathrm{Gumbel}(0,1).
\label{eq:gumbel_delta}
\end{equation}
The output of \eqref{eq:gumbel_delta} is binary by construction; hence,
constraint~\eqref{eq:constraint5} is satisfied exactly. However, the
$\arg\max$ operator is non-differentiable and has zero gradient almost
everywhere, which prevents direct gradient propagation through the scheduling
decision. To enable end-to-end training of the scheduling head, we employ the
straight-through Gumbel-Softmax estimator~\cite{Gumbel-Softmax}.
Specifically, a temperature-controlled continuous relaxation of the same
Gumbel-perturbed logits is defined as:
\begin{equation}
\tilde{\delta}_{l}[t]
=
\frac{
\exp\!\left(
(\varphi^{\delta}_{l,1}[t]+g_{l,1}[t])/\tau
\right)
}{
\displaystyle
\sum_{k\in\{0,1\}}
\exp\!\left(
(\varphi^{\delta}_{l,k}[t]+g_{l,k}[t])/\tau
\right)
}
\in(0,1),
\label{eq:gumbel_soft}
\end{equation}
where $\tau>0$ denotes the Gumbel-Softmax temperature. The relaxed variable
is then combined with the hard binary sample through:
\begin{equation}
\delta^{\sf st}_{l}[t]
=
\delta_{l}[t]
+
\tilde{\delta}_{l}[t]
-
\mathrm{sg}\!\left(
\tilde{\delta}_{l}[t]
\right),
\label{eq:straight_through}
\end{equation}
where $\mathrm{sg}(\cdot)$ denotes the stop-gradient operator. During the
forward pass, the last two terms in \eqref{eq:straight_through} cancel
numerically, yielding $\delta^{\sf st}_{l}[t]=\delta_l[t]\in\{0,1\}$.
Hence, the scheduling action remains strictly feasible. During the backward
pass, however, the stop-gradient term contributes no derivative, and the
gradient is approximated by that of the differentiable surrogate
$\tilde{\delta}_{l}[t]$ in \eqref{eq:gumbel_soft}. Consequently, the
scheduling head can be optimized using standard backpropagation despite the
discrete nature of the scheduling variable.
The temperature $\tau$ controls the smoothness of the continuous relaxation.
As $\tau$ decreases, $\tilde{\delta}_{l}[t]$ becomes increasingly concentrated
around the corresponding hard categorical decision, whereas larger values of
$\tau$ yield smoother gradients. Since the straight-through estimator is
generally biased, $\tau$ governs the trade-off between the closeness of the
relaxation to the discrete action and the numerical stability of
gradient-based learning. Accordingly, constraint~\eqref{eq:constraint5} is
enforced exactly in the forward computation, while the combinatorial
scheduling policy remains trainable through backpropagation.

\paragraph{Unit-Norm Receive Beamformer \eqref{eq:constraint2}}
For each sensor $l$, the beamforming head produces a real-valued vector
$\tilde{\mathbf{w}}_{l}[t]\in\mathbb{R}^{2M}$ containing the stacked real
and imaginary components of the corresponding complex receive beamforming
vector. The Euclidean norm of this real-valued representation is equivalent
to the $\ell_{2}$ norm of its complex counterpart. Constraint~\eqref{eq:constraint2}
requires $\|\mathbf{w}_{l}[t]\|_{2}^{2}=\delta_{l}[t]$, such that the
beamformer has unit norm when sensor $l$ is scheduled and reduces to the
zero vector otherwise. To enforce these two regimes, we apply a two-stage
mapping to the raw beamformer output.
First, the unconstrained output is normalized according to:
\begin{equation}
\hat{\mathbf{w}}_{l}[t]
=
\frac{\tilde{\mathbf{w}}_{l}[t]}
{\|\tilde{\mathbf{w}}_{l}[t]\|_{2}+\epsilon},
\qquad
0<\epsilon\ll1,
\label{eq:beam_norm}
\end{equation}
where $\epsilon$ is a small positive constant introduced for numerical
stability. This normalization yields
$\|\hat{\mathbf{w}}_{l}[t]\|_{2}\approx1$ whenever
$\|\tilde{\mathbf{w}}_{l}[t]\|_{2}$ is nonzero. The normalized beamformer
is then gated by the scheduling decision of the corresponding sensor as
\begin{equation}
\mathbf{w}_{l}[t]
=
\delta^{\sf st}_{l}[t]\hat{\mathbf{w}}_{l}[t].
\end{equation}
Since the forward value of $\delta^{\sf st}_{l}[t]$ is binary, it satisfies
$(\delta^{\sf st}_{l}[t])^{2}=\delta^{\sf st}_{l}[t]$. Consequently,
\begin{equation}
\|\mathbf{w}_{l}[t]\|_{2}^{2}
=
\delta_{l}[t]^{2}
\|\hat{\mathbf{w}}_{l}[t]\|_{2}^{2}
\approx
\delta_{l}[t],
\label{eq:beam_identity}
\end{equation}
which recovers the two operating regimes specified by
constraint~\eqref{eq:constraint2}. In particular, when $\delta_l[t]=1$,
the resulting beamformer is approximately unit norm, whereas
$\delta_l[t]=0$ forces $\mathbf{w}_l[t]=\mathbf{0}$. Neither operation is
sufficient on its own: normalization alone cannot deactivate the beamformer
for an unscheduled sensor, while gating alone does not control its norm.
Their composition therefore provides a direct action-level mechanism for
enforcing the required beamforming structure.

\paragraph{Power Budget Constraint \eqref{eq:constraint1}}
For each sensor $l$, the power control head outputs the mean
$\alpha^{\sf p}_{l}[t]$ and log standard deviation
$\log \sigma^{\sf p}_{l}[t]$ of a Gaussian policy. During training, a
reparameterized sample is generated as
$
\tilde{p}_{l}[t]
=
\alpha^{\sf p}_{l}[t]
+
\sigma^{\sf p}_{l}[t]\xi_l,
\xi_l\sim\mathcal{N}(0,1)
$. Since
$\tilde{p}_{l}[t]\in\mathbb{R}$ is unconstrained, it is mapped to the
admissible power range through a sigmoid transformation and subsequently
gated by the corresponding scheduling decision as:
\begin{equation}
p_{l}[t]
=
\frac{P^{\max}_{l}}
{1+\exp\!\left(-\tilde{p}_{l}[t]\right)}
\,\delta^{\sf st}_{l}[t].
\label{eq:power_gate}
\end{equation}
Because the sigmoid output lies in $(0,1)$, a scheduled sensor satisfies
$0<p_l[t]<P_l^{\max}$, whereas an unscheduled sensor is assigned zero
transmit power through $\delta_l^{\sf st}[t]=0$. Consequently, the
power-budget constraint~\eqref{eq:constraint1} is satisfied by
construction for every sensor and time slot. Moreover, the sigmoid
transformation provides a smooth and differentiable mapping from the
unconstrained policy output to the feasible power interval, thereby
enabling gradient-based optimization of the power-control head while
preserving action feasibility.

Consequently, every action generated by the safe actor, throughout training 
and during both imagined and real-environment rollouts, satisfies 
constraints~\eqref{eq:constraint1}, \eqref{eq:constraint2}, 
and~\eqref{eq:constraint5} by construction. Embedding these feasibility 
requirements directly into the actor output mappings removes the need to 
explicitly account for the corresponding constraints in the learning 
objective. This, in turn, avoids introducing additional penalty terms that 
may interfere with the underlying control objective. Moreover, end-to-end 
gradient-based training is preserved, since the associated output mappings 
are either differentiable or equipped with a straight-through differentiable 
surrogate.

\subsubsection{Constrained MDP Formulation of Constraints \eqref{eq:constraint3} and \eqref{eq:constraint4}}\label{sec:CMDP}
The stabilizability rate constraint~\eqref{eq:constraint3} and the state 
estimation error constraint~\eqref{eq:constraint4} cannot be enforced through 
the same action-level mappings used for the constraints discussed previously. 
In particular, the achievable rate in~\eqref{eq:constraint3} depends on the 
SINR $\Gamma_l[t]$ in~\eqref{SINR}, which is jointly determined by the 
scheduling, receive beamforming, and transmit power decisions of all sensors 
through the multiuser interference term, as well as by the instantaneous 
channel realization. Moreover, the state estimation error in 
\eqref{eq:constraint4} depends on the evolution of the AoI through 
\eqref{AoI-update} and, consequently, on the sequence of past scheduling and 
transmission outcomes. Therefore, these constraints cannot, in general, be 
guaranteed through a pointwise projection of the current action.

To accommodate their trajectory-dependent and stochastic nature, 
constraints~\eqref{eq:constraint3} and~\eqref{eq:constraint4} are incorporated 
into a trajectory-level expected cost constraint. Accordingly, problem 
$\mathcal{P}1$ is reformulated as a CMDP, 
denoted by
$\mathcal{M}=\langle \mathbf{o}[t],\mathbf{a}[t],r[t],c[t],b,\gamma\rangle$,
where $c[t]$ denotes the instantaneous constraint-violation cost and $b$ is the 
prescribed safety budget. The instantaneous 
cost aggregates the positive residuals associated with the relaxed 
stabilizability rate and state estimation error constraints as illustrated in \eqref{eq:cost},
\begin{figure*}[t!]
\hrule
\centering
\begin{equation}
c[t]
=
\min\!\left(
\sum_{l\in\mathbb{L}}
\left(
\underbrace{
\left[
\delta_l[t]\log_2\!\left|\det(\mathbf{A}_l)\right|
-
R_l[t]
\right]^{+}
}_{\text{rate-constraint violation}}
+
\varrho
\underbrace{
\left[
\mathrm{MSE}\!\left(E_l[t+1]\right)
-
e_l^{\sf th}
\right]^{+}
}_{\text{estimation-error violation}}
\right),
\,c^{\sf max}
\right),
\label{eq:cost}
\end{equation}
\hrule
\end{figure*}
where $[x]^{+}=\max\{0,x\}$, $\varrho>0$ is a weighting coefficient 
that balances the state estimation error residual against the rate residual, 
and $c^{\sf max}>0$ is a saturation threshold introduced to limit excessively 
high instantaneous costs.

Let $J_c(\pi)
=
\mathbb{E}_{\pi}
\left[
\sum_{t=1}^{T}
\gamma^{t-1}c[t]
\right]$
denotes the expected discounted cumulative cost under policy $\pi$. The resulting 
CMDP is then formulated as:
\begin{equation}
\max_{\pi}\; J_r(\pi)
\qquad
\mathrm{s.t.}
\qquad
J_c(\pi)\leq b.
\label{eq:cmdp}
\end{equation}
Since $c[t]\geq0$, choosing $b=0$ requires the discounted cumulative violation cost 
to vanish almost surely, provided that a zero-cost policy exists. In practice, 
however, a small positive value of $b$ can be adopted to allow limited 
constraint violations under stochastic channel conditions and to avoid an 
overly restrictive feasible policy set.

\subsection{Learning Method}
\begin{figure*}
    \centering    \includegraphics[width=.95\linewidth]{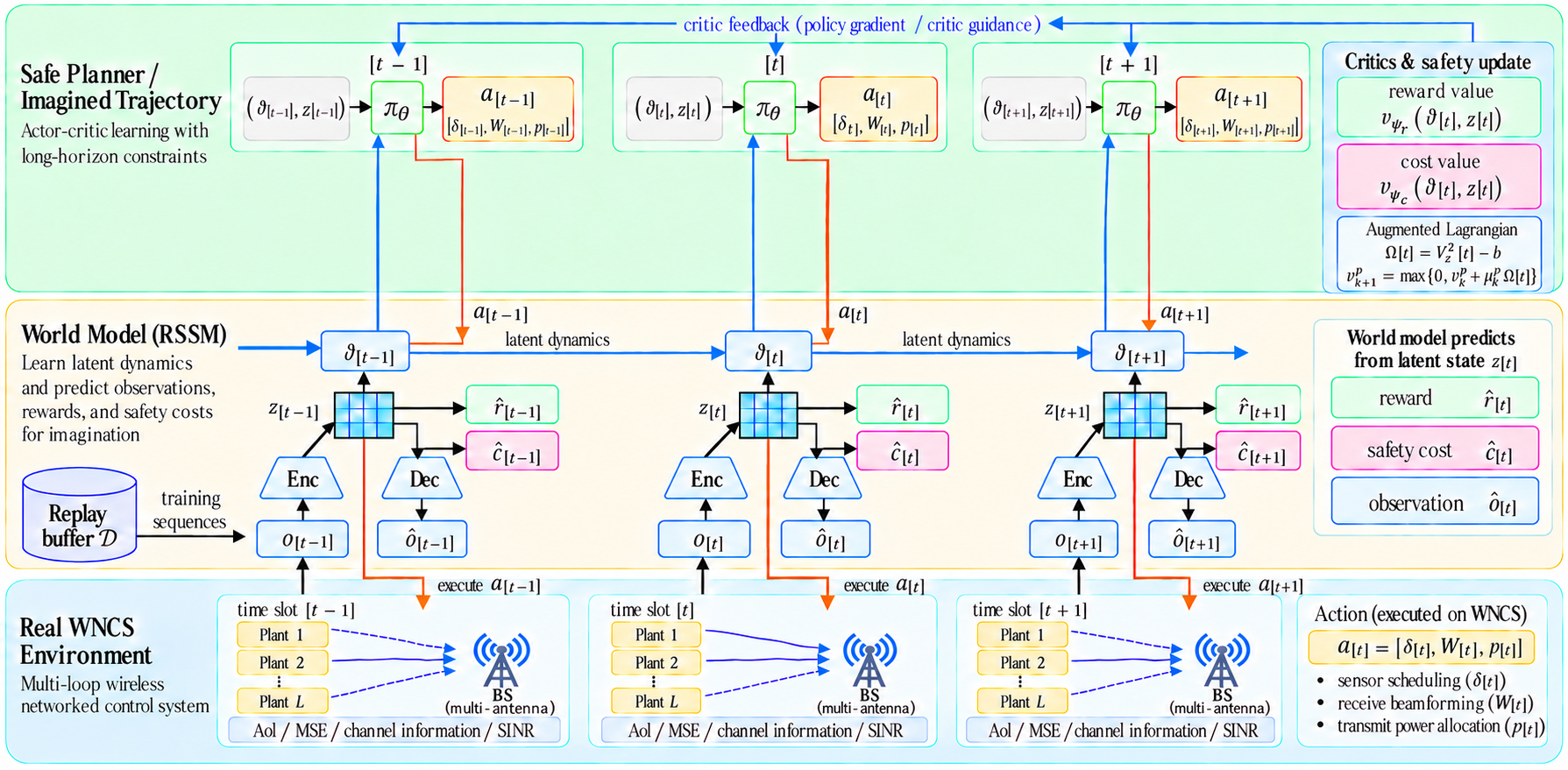}
    \caption{Architecture of the proposed WMDRL algorithm.}
    \label{fig:sys_mod}
\end{figure*}

The proposed WMDRL algorithm comprises three main components: 
i) a world model that maps the high-dimensional observation space into a 
compact latent representation and predicts the reward and cost associated 
with candidate actions; ii) reward and cost critics that estimate the 
corresponding long-term reward and cost values under a given action; and 
iii) a safe actor that selects actions to maximize the expected reward while 
satisfying the prescribed safety constraints. The overall architecture of the
proposed WMDRL algorithm and the interactions among its main components are
illustrated in Fig.~\ref{fig:sys_mod}. The detailed architectures and 
functions of these components are described in the following subsections.

\subsubsection{World Model Learning}\label{WM_learn}
The world model consists of an observation encoder, a recurrent state-space 
model (RSSM) for learning the latent system dynamics, and prediction heads 
for the observation, reward, and cost. Specifically, the observation encoder 
maps the high-dimensional sensory input into a compact discrete latent 
representation, while the RSSM captures the temporal evolution of the latent 
state conditioned on the agent's actions. This latent dynamics model enables 
the agent to predict future latent states, rewards, and costs without requiring 
direct interaction with the actual environment.
At each time slot $t$, the world model receives the observation 
$\mathbf{o}[t]$ and the action $\mathbf{a}[t]$. The observation encoder first 
maps $\mathbf{o}[t]$ into a discrete latent representation $z[t]$. The latent 
variable $z[t]$, together with the action $\mathbf{a}[t]$, is then processed 
by the recurrent dynamics model to predict the subsequent latent state 
$\hat{z}[t+1]$ without direct access to the future observation 
$\mathbf{o}[t+1]$. The complete latent model state is represented by the pair 
$\left(\vartheta[t],z[t]\right)$, where $\vartheta[t]$ denotes the recurrent 
deterministic hidden state and $z[t]$ denotes the stochastic latent state.
Based on the combined latent state $\left(\vartheta[t],z[t]\right)$, the 
corresponding decoder and prediction heads reconstruct the observation 
$\hat{\mathbf{o}}[t]$ and estimate the immediate reward $\hat{r}[t]$ and cost 
$\hat{c}[t]$. The same latent representation is also provided to the actor and 
critic networks. In particular, the actor determines the subsequent action, 
while the reward and cost critics estimate the corresponding value functions, 
denoted by 
$\upsilon_{\psi_{\sf r}}\!\left(\vartheta[t],z[t]\right)$ and 
$\upsilon_{\psi_{\sf c}}\!\left(\vartheta[t],z[t]\right)$, respectively, 
where $\psi_{\sf r}$ and $\psi_{\sf c}$ represent the learnable parameters of 
the reward and cost critics. The individual components of the proposed world 
model are described as follows:
\begin{equation}
\begin{array}{r@{\,}l@{\hspace{.1cm}}l}
  & \text{Sequence model:}     & \vartheta[t] = f_\phi(\vartheta[t-1], z[t-1], \mathbf{a}[t-1]), \\[1pt]
  & \text{Encoder:}            & z[t] \sim q_\phi(z[t] \mid \vartheta[t],\mathbf{o}[t]), \\[1pt]
  & \text{Transition prior:} & \hat{z}[t] \sim p_\phi(\hat{z}[t] \mid \vartheta[t]), \\[1pt]
  & \text{Reward predictor:}   & \hat{r}[t] \sim p_\phi(\hat{r}[t] \mid \vartheta[t], z[t]), \\[1pt]
  & \text{Cost predictor:} & \hat{c}[t] \sim p_\phi(\hat{c}[t] \mid \vartheta[t], z[t]), \\[1pt]
  & \text{Decoder:}            & \hat{\mathbf{o}}[t] \sim p_\phi(\hat{\mathbf{o}}[t] \mid \vartheta[t], z[t]),
\end{array}
\end{equation}
where all components are implemented using multilayer perceptrons (MLPs), 
and $\phi$ denotes the collective set of learnable parameters of the world 
model. The world model parameters $\phi$ are jointly optimized over batches 
of sequential data consisting of observations $\mathbf{o}[1:\overline{T}]$, actions 
$\mathbf{a}[1:\overline{T}]$, rewards $r[1:\overline{T}]$, and costs $c[1:\overline{T}]$ collected over the 
imagination horizon $t=1,\ldots,\overline{T}$, where $\overline{T}$ shows the imagination horizon length. The training objective comprises three loss 
terms: the prediction loss $\mathcal{L}_{\sf pred}$, the transition loss 
$\mathcal{L}_{\sf tran}$, and the representation loss 
$\mathcal{L}_{\sf rep}$. These terms are weighted by 
$\varpi_{\sf pred}=1$, $\varpi_{\sf tran}=1$, and 
$\varpi_{\sf rep}=0.3$, respectively. Accordingly, the overall world model 
training objective is formulated as follows:
\begin{equation}
\mathcal{L}(\phi) \doteq \mathbb{E}_{q_\phi}\Bigg[\sum_{t=1}^{\overline{T}} \big(\varpi_{\sf pred}\mathcal{L}_{\sf pred}(\phi) + \varpi_{\sf tran}\mathcal{L}_{\sf tran}(\phi) + \varpi_{\sf rep}\mathcal{L}_{\sf rep}(\phi)\big)\Bigg].
\label{eq:world_model_loss}
\end{equation}
In the overall training objective, the prediction loss 
$\mathcal{L}_{\sf pred}$ is used to jointly train the observation decoder 
and the reward and cost predictors by minimizing the negative log-likelihood 
of their respective target variables. Specifically, 
$\mathcal{L}_{\sf pred}$ is defined as follows:
\begin{equation}
\begin{aligned}
\mathcal{L}_{\sf pred}(\phi) \doteq &  -\log p_\phi(\hat{\mathbf{o}}[t] \mid \vartheta[t], z[t]) - \log p_\phi(\hat{r}[t] \mid \vartheta[t], z[t]) \\
&- \log p_\phi(\hat{c}[t] \mid \vartheta[t], z[t]).
\end{aligned}
\label{eq:L_pred} 
\end{equation}
Subsequently, the transition loss minimizes the Kullback-Leibler (KL) 
divergence between the transition prior 
$p_{\phi}(\hat{z}[t]\mid\vartheta[t])$ and the posterior stochastic latent 
representation $q_{\phi}(z[t]\mid\vartheta[t],\mathbf{o}[t])$. Accordingly, 
the transition loss is defined as follows:
\begin{equation}
\begin{aligned}
\mathcal{L}_{\sf tran}(\phi)
\doteq
\max\Bigg(
1,\,
D_{\mathrm{KL}}\Big[
&\mathrm{sg}\!\left(q_\phi(z[t]\mid\vartheta[t],\mathbf{o}[t])\right)
\\
&\big\|\,p_\phi(\hat{z}[t]\mid\vartheta[t])
\Big]
\Bigg).
\end{aligned}
\label{eq:L_tran}
\end{equation}
Finally, the representation loss $\mathcal{L}_{\sf rep}$ encourages the 
learned latent representations to be predictable under the transition model, 
thereby facilitating efficient sampling from the factorized latent dynamics 
during imagined rollouts. Accordingly, the representation loss is defined 
as:
\begin{equation}
\begin{aligned}
\mathcal{L}_{\sf rep}(\phi)
\doteq
\max\Bigg(
1,\,
D_{\mathrm{KL}}\Big[
&q_\phi\!\left(z[t]\mid\vartheta[t],\mathbf{o}[t]\right)
\\[-0.2em]
&\Big\|
\mathrm{sg}\!\left(
p_\phi\!\left(z[t]\mid\vartheta[t]\right)
\right)
\Big]
\Bigg).
\end{aligned}
\label{eq:L_rep}
\end{equation}
Without an appropriate regularization mechanism, the transition and 
representation objectives may admit a degenerate solution in which the 
encoder maps the observations to an input-independent latent representation. 
Such a representation can be predicted trivially by the latent dynamics 
model but carries little useful information about the underlying observation. 
To mitigate this issue, we employ the free-bits mechanism by lower-bounding 
both KL-divergence terms at $1$ nat. Consequently, when the divergence between 
the posterior $q_\phi(z[t]\mid\vartheta[t],\mathbf{o}[t])$ and the transition 
prior $p_\phi(z[t]\mid\vartheta[t])$ falls below this threshold, the 
corresponding KL term becomes locally constant and ceases to contribute 
gradients that would further reduce the divergence. This prevents excessive 
regularization of the latent representation and allows the prediction 
objective to preserve task-relevant information in the learned latent state.

\subsubsection{Critics Learning}\label{critics_learn}
The actor--critic framework serves as the planning module for jointly 
optimizing sensor scheduling, transmit power allocation, and receive 
beamforming over imagined trajectories generated by the learned world model. 
The reward and cost critic networks estimate the long-term cumulative reward 
and cost, respectively, associated with the latent state-action trajectories. 
To obtain low-variance targets that account for both short- and long-term 
outcomes, we employ the temporal-difference $\mathrm{TD}(\lambda)$ return, 
which combines the predicted immediate reward or cost with the corresponding 
value estimates over the imagined horizon. The resulting reward and cost 
targets are defined in \eqref{eq:R_TD} and \eqref{eq:C_TD}, 
\begin{figure*}[t!]
 \hrule
    \centering
\begin{equation}
V_{\sf r}^{\lambda}[t] =
\begin{cases}
\hat{r}[t]
+\gamma\!\left[
(1-\lambda)
\upsilon_{\psi_{\sf r}}\!\left(\vartheta[t+1],z[t+1]\right)
+\lambda V_{\sf r}^{\lambda}[t+1]
\right],
& t<\overline{T}, \\[1mm]
\upsilon_{\psi_{\sf r}}\!\left(\vartheta[\overline{T}],z[\overline{T}]\right),
& t=\overline{T},
\end{cases}
\label{eq:R_TD}
\end{equation}
\begin{equation}
V_{\sf c}^{\lambda}[t] =
\begin{cases}
\hat{c}[t]
+\gamma\!\left[
(1-\lambda)
\upsilon_{\psi_{\sf c}}\!\left(\vartheta[t+1],z[t+1]\right)
+\lambda V_{\sf c}^{\lambda}[t+1]
\right],
& t<\overline{T}, \\[1mm]
\upsilon_{\psi_{\sf c}}\!\left(\vartheta[\overline{T}],z[\overline{T}]\right),
& t=\overline{T}.
\end{cases}
\label{eq:C_TD}
\end{equation}
 \hrule
\end{figure*}
where $ V_{\sf r}^{\lambda}[t] $ and $ V_{\sf c}^{\lambda}[t] $ denote the long-term reward and cost estimation.

Based on the $\mathrm{TD}(\lambda)$ targets in \eqref{eq:R_TD} and 
\eqref{eq:C_TD}, the reward and cost critics are trained using distributional 
regression. Specifically, their respective loss functions are defined as:
\begin{equation}
    \mathcal{L}(\psi_{\sf r})
    =
    \mathbb{E}_{t}\!\left[
    -\mathrm{sg}\!\left[
    \operatorname{twohot}\!\left(\Xi^{\sf r}[t]\right)
    \right]^{\top}
    \log p_{\psi_{\sf r}}
    \!\left(\cdot\mid\vartheta[t],z[t]\right)
    \right],
    \label{eq:loss_vr}
\end{equation}
\begin{equation}
    \mathcal{L}(\psi_{\sf c})
    =
    \mathbb{E}_{t}\!\left[
    -\mathrm{sg}\!\left[
    \operatorname{twohot}\!\left(\Xi^{\sf c}[t]\right)
    \right]^{\top}
    \log p_{\psi_{\sf c}}
    \!\left(\cdot\mid\vartheta[t],z[t]\right)
    \right],
    \label{eq:loss_vc}
\end{equation}
where: $\Xi^{\sf r}[t]\operatorname{symlog}\!\left(V_{\sf r}^{\lambda}[t]\right),$ and $\Xi^{\sf c}[t]
\operatorname{symlog}\!\left(V_{\sf c}^{\lambda}[t]\right)$
with the symmetric logarithmic transformation defined as: $\operatorname{symlog}(x)=\operatorname{sign}(x)\log\!\left(1+|x|\right).$
This transformation compresses the dynamic range of the reward and cost 
targets while preserving their signs.

The reward and cost critics output categorical distributions over the discrete 
support
$\chi=\{\zeta_1,\ldots,\zeta_{|\chi|}\}$ through a softmax layer. Each 
transformed target $\Xi^{\sf u}[t]$, where 
${\sf u}\in\{{\sf r},{\sf c}\}$, is represented by a two-hot encoding over 
its two adjacent support points. Specifically, for
$\zeta_j\leq\Xi^{\sf u}[t]\leq\zeta_{j+1}$, the $q$-th component of the target 
distribution is given by:
\begin{equation}
\operatorname{twohot}\!\left(\Xi^{\sf u}[t]\right)_q
=
\begin{cases}
\dfrac{\zeta_{j+1}-\Xi^{\sf u}[t]}
      {\zeta_{j+1}-\zeta_j},
& q=j,
\\[7pt]
\dfrac{\Xi^{\sf u}[t]-\zeta_j}
      {\zeta_{j+1}-\zeta_j},
& q=j+1,
\\[7pt]
0,
& \text{otherwise}.
\end{cases}
\label{eq:2hot}
\end{equation}
Hence, the target probability mass is linearly interpolated between the two 
support points surrounding $\Xi^{\sf u}[t]$, and the resulting two-hot vector 
sums to unity. The stop-gradient operator in \eqref{eq:loss_vr} and 
\eqref{eq:loss_vc} prevents gradients from propagating through the 
$\mathrm{TD}(\lambda)$ targets during critic optimization.

\subsubsection{Safe Actor Learning}\label{actor_learn}
The safe actor is optimized over latent trajectories imagined by the learned 
world model, thereby reducing the need for direct interactions with the actual 
environment during policy optimization. Each imagined rollout is initialized 
from a latent model state inferred from a sequence sampled from the replay 
buffer and is subsequently propagated over a horizon of $T$ steps. At each 
imagined time step, the actor generates an action according to $\pi_{\theta}$, 
while the learned latent dynamics model predicts the corresponding successor 
state. The reward and cost predictors are evaluated along the resulting 
trajectory, and their predictions are aggregated into the 
$\mathrm{TD}(\lambda)$ returns $V_{\sf r}^{\lambda}[t]$ and 
$V_{\sf c}^{\lambda}[t]$ defined in \eqref{eq:R_TD} and \eqref{eq:C_TD}, 
respectively.
Since the operations along the imagined trajectory are differentiable, or 
equipped with a straight-through differentiable surrogate for the discrete 
scheduling decisions, gradients can be propagated through the learned latent 
dynamics to optimize the actor parameters $\theta$. The actor is trained to 
maximize the predicted long-term reward and policy entropy while satisfying 
the prescribed cost budget. To incorporate the safety requirement into policy 
optimization, we employ an augmented Lagrangian formulation. Specifically, 
the actor loss is defined as \eqref{eq:actor_loss},
\begin{figure*}[t!]
\hrule
\centering
\begin{equation}
\mathcal{L}(\theta)
=
-\sum_{t=1}^{T}
\left[
V_{\sf r}^{\lambda}[t]
+
\eta
\mathcal{H}\!\left[
\pi_{\theta}
\!\left(
\mathbf{a}[t]\mid\vartheta[t],z[t]
\right)
\right]
-
\Psi\!\left(
\Omega[t],
\nu^{\sf p}_{\kappa},
\mu^{\sf p}_{\kappa}
\right)
\right],
\qquad
\Omega[t]
=
V_{\sf c}^{\lambda}[t]-b,
\label{eq:actor_loss}
\end{equation}
\hrule
\end{figure*}
where $\eta>0$ denotes the entropy-regularization coefficient, $\Omega[t]$ 
represents the cost-budget residual, and $\Psi(\cdot)$ denotes the augmented 
Lagrangian penalty function. Following the Powell-Hestenes-Rockafellar 
formulation for inequality constraints, the penalty term is given by:
\begin{equation}
\Psi\!\left(
\Omega[t],
\nu^{\sf p}_{\kappa},
\mu^{\sf p}_{\kappa}
\right)
=
\begin{cases}
\nu^{\sf p}_{\kappa}\Omega[t]
+
\dfrac{\mu^{\sf p}_{\kappa}}{2}\Omega[t]^2,
&
\nu^{\sf p}_{\kappa}
+
\mu^{\sf p}_{\kappa}\Omega[t]
\geq 0,
\\[3mm]
-\dfrac{
\left(\nu^{\sf p}_{\kappa}\right)^2
}{
2\mu^{\sf p}_{\kappa}
},
&
\text{otherwise},
\end{cases}
\label{eq:aug_lagrangian}
\end{equation}
where $\kappa$ denotes the policy-update iteration, 
$\nu^{\sf p}_{\kappa}\geq0$ is the Lagrange multiplier associated with the 
safety constraint, and $\mu^{\sf p}_{\kappa}>0$ denotes the penalty coefficient. 
The multiplier is updated according to
\begin{equation}
\nu^{\sf p}_{\kappa+1}
=
\max\!\left\{
0,\,
\nu^{\sf p}_{\kappa}
+
\mu^{\sf p}_{\kappa}\Omega[t]
\right\}.
\label{eq:lambda_update}
\end{equation}
Accordingly, when the predicted cost exceeds the prescribed budget, the 
augmented Lagrangian term increases the penalty imposed on unsafe policies, 
whereas policies satisfying the cost requirement are subjected to a reduced 
safety penalty. This mechanism enables the actor to improve the reward 
objective while explicitly accounting for the safety requirement during 
imagined policy optimization. The overall WMDRL training procedure is summarized
in Algorithm~\ref{alg:wmdrl}.

\begin{algorithm}[!t]
\caption{Proposed WMDRL Algorithm}
\label{alg:wmdrl}
\small
\renewcommand{\algorithmicensure}{\textbf{Output:}}
\begin{algorithmic}[1]
\REQUIRE Episodes $\overline{E}$; updates per episode
$\overline{U}$; episode horizon $T$; imagination horizon
$\overline{T}$; batch size $N_{\sf B}$; sequence length $K$;
warm-up updates $N_{\sf wu}$; cost budget $b$;
penalty coefficient $\mu^{\sf p}>0$; discount factor $\gamma=1$.
\ENSURE Trained actor $\pi_\theta$ and world model $\phi$.

\STATE Initialize $\phi,\theta,\psi_{\sf r},\psi_{\sf c}$;
set $\nu_0^{\sf p}=0$, $\kappa=0$, and $j=0$.
\STATE Populate $\mathcal D$ with exploratory episodes
using \eqref{eq:gumbel_delta}--\eqref{eq:power_gate}.

\FOR{$\overline e=1,\ldots,\overline E$}
    \STATE Reset the WNCS and recurrent state; observe $\mathbf o[1]$.
    \FOR{$t=1,\ldots,T$}
        \STATE Infer $(\vartheta[t],z[t])$ using the RSSM posterior.
        \STATE Sample $\mathbf a[t]\sim
        \pi_\theta(\cdot\mid\vartheta[t],z[t])$
        using \eqref{eq:gumbel_delta}--\eqref{eq:power_gate}.
        \STATE Execute $\mathbf a[t]$; obtain $\mathbf o[t+1]$,
        $r[t]$ from \eqref{eq:reward_primary},
        and $c[t]$ from \eqref{eq:cost}.
        \STATE Store $(\mathbf o[t],\mathbf a[t],r[t],c[t],
        \mathbf o[t+1])$ in $\mathcal D$.
    \ENDFOR
    \FOR{$\overline u=1,\ldots,\overline U$}
        \STATE Sample $N_{\sf B}$ sequences of length $K$
        from $\mathcal D$, respecting episode boundaries.
        \STATE Update $\phi$ by minimizing
        \eqref{eq:world_model_loss}; $j\gets j+1$.
        \IF{$j>N_{\sf wu}$}
            \STATE Infer starting latent states using the
            updated posterior and detach their gradients.
            \STATE Imagine trajectories over $\overline T$
            using $\pi_\theta$ and the RSSM prior;
            predict rewards and costs.
            \STATE Compute $V_{\sf r}^{\lambda}$ and
            $V_{\sf c}^{\lambda}$ backward using
            \eqref{eq:R_TD}--\eqref{eq:C_TD},
            with critic bootstrap at $\overline T$.
            \STATE Set $\mu_\kappa^{\sf p}$;
            compute $\Omega[t]=V_{\sf c}^{\lambda}[t]-b$
            and the penalty \eqref{eq:aug_lagrangian}.
            \STATE Update $\theta$ using \eqref{eq:actor_loss},
            differentiating through the fixed world model
            and critics.
            \STATE Update $\psi_{\sf r},\psi_{\sf c}$ using
            \eqref{eq:loss_vr}--\eqref{eq:loss_vc}
            with detached two-hot targets.
            \STATE $\nu_{\kappa+1}^{\sf p}\gets
            \max\{0,\nu_\kappa^{\sf p}
            +\mu_\kappa^{\sf p}\Omega[t]\}$;
            $\kappa\gets\kappa+1$.
        \ENDIF
    \ENDFOR
\ENDFOR
\end{algorithmic}
\end{algorithm}


\section{Simulation Setup}
\label{subsec:setup}
 
We consider a single-cell uplink SDMA network with $L=8$ single-antenna
sensors, $L$ independent control loops, and a BS equipped with $M=5$
receive antennas. Sensor locations are sampled uniformly in area within
an annulus of inner radius $1$~m and outer radius $60$~m, and are
resampled every $50$ training episodes. The channel is
$\mathbf{h}_l[t]=\sqrt{\beta_l}\mathbf{g}_l[t]$, where
$\mathbf{g}_l[t]=0.9\mathbf{g}_l[t-1]
+\sqrt{1-0.9^2}\boldsymbol{\varsigma}_l[t]$ and
$\boldsymbol{\varsigma}_l[t]\sim\mathcal{CN}(\mathbf{0},\mathbf{I}_M)$.
The large-scale gain is $\beta_l=10^{-\mathrm{PL}_l/10}$, with
$\mathrm{PL}_l=30+30\log_{10}(d_l/(1\,\mathrm{m}))+X_l$ in dB
and $X_l\sim\mathcal{N}(0,4^2)$ in dB; geometry and shadowing remain
fixed within each placement. Each plant has state dimension $N_s=3$.
Its state matrix is randomly generated and scaled to satisfy
$|\det(\mathbf{A}_l)|\simeq1.2+0.1(l-1)$ for $l=1,\ldots,8$,
and its process-noise covariance is
$\boldsymbol{\Theta}_l=5\times10^{-5}\mathbf{I}_3$.
Thus, every plant is open-loop unstable and has a positive
stabilizability rate threshold. 
Table~\ref{tab:params} lists the implemented parameters, where LR denotes
learning rate and EMA denotes exponential moving average.

\begin{table}[!t]
\centering
\caption{Main Simulation and Learning Parameters}
\label{tab:params}
\renewcommand{\arraystretch}{1.05}
\setlength{\tabcolsep}{4pt}
\footnotesize
\begin{tabular}{@{}p{0.57\columnwidth}p{0.35\columnwidth}@{}}
\hline
\textbf{Parameter} & \textbf{Value}\\
\hline
Sensors / BS antennas / plant dimension & $8/5/3$\\
Cell radius / exclusion radius & $60/1$ m\\
Reference path loss at $1$ m & $30$ dB\\
Path-loss exponent / shadowing std. dev. & $3/4$ dB\\
Channel correlation & $0.9$\\
Sensor placement resampling & Every 50 episodes\\
Per-sensor power limit / noise power & $0.4$ W / $10^{-10}$\\
Blocklength / decoding error probability & $200/10^{-5}$\\
Process-noise covariance & $5\times10^{-5}\mathbf{I}_3$\\
MSE threshold / MSE cap / AoI cap & $0.05/50/10$\\
Episode horizon & 50 slots\\
MSE residual weight / per-slot cost cap & $0.5/3$\\
Discounted cost budget / discount factor & $0.05/1$\\
\hline
\multicolumn{2}{@{}l}{\textit{WMDRL parameters}}\\
\hline
Recurrent state / categorical latent & $256/(16\times16)$\\
Hidden units / batch size / sequence length & $512/24/16$\\
Imagination horizon / TD parameter & $8/0.95$\\
KL free-nats threshold  & $1$\\
Twohot bins / symlog range & $255/[-20,20]$\\
LR, world model / actor and critics & $3\times10^{-4}/10^{-4}$\\
Actor entropy weight & $3\times10^{-4}$\\
Critic EMA rate & $0.02$\\
Training iterations / collection interval & $8000/5$\\
Replay capacity / expert seed episodes & $5000/8$ episodes\\
World-model warm-up & 60 iterations\\
Penalty coefficient / multiplier cap & $0.5/10$\\
Dual step size & $10^{-2}$\\
\hline
\multicolumn{2}{@{}l}{\textit{SAC-Lag parameters}}\\
\hline
Hidden units / batch size & $256/256$\\
LR, actor, critics, and temperature & $10^{-4}$\\
Replay capacity / random-action warm-up & $200000/2500$ steps\\
Penalty coefficient / multiplier cap & $1.0/70$\\
Dual step size & $10^{-2}$\\
\hline
\end{tabular}
\end{table}

The proposed WMDRL agent is compared against one model-free constrained RL
baseline and three non-learning benchmarks. \emph{(i) SAC-Lagrangian
(SAC-Lag):} a model-free soft actor-critic agent with twin reward and cost
critics. It is trained on the same environment, reward~\eqref{eq:reward_primary},
cost~\eqref{eq:cost}, and budget $b$ as WMDRL, for the same number of training
episodes and over the same sequence of user placements. Its actor uses the
same straight-through Gumbel-Softmax scheduling head and sigmoid power gate
as the safe actor, but it is conditioned on the raw observation
$\mathbf{o}[t]$ instead of the model state $(\vartheta[t],z[t])$. \emph{(ii) RR+ZF} and
\emph{(iii) RR+MMSE:} at each slot, $k=2$ sensors are scheduled in
round-robin (RR) order, regardless of their AoI and channel states, and their
signals are recovered by zero-forcing (ZF) or minimum mean squared error (MMSE) receive beamforming,
respectively. Transmit powers follow open-loop fractional power control,
$p_l[t]=P_l^{\max}(\beta_{\min}/\beta_l)^{0.8}$,
where $\beta_{\min}$ is the weakest large-scale gain in the scheduled set. \emph{(iv) AO+FP:} an alternating optimization (AO) reference in which the problem is divided into three distinct subproblems:
power allocation, receive beamforming, and scheduling indicator
subproblems. These subproblems are then convexified using the fractional programming (FP)
method and solved iteratively until convergence. The non-learning benchmarks use perfect CSI.
All learned policies are evaluated deterministically, i.e., with the
$\arg\max$ schedule and the mean power. Two metrics are reported: (i) the
objective value $\sum_{t}\sum_{l}\mathrm{MSE}(\mathbf{E}_l[t+1])$ of
$\mathcal{P}1$ in~\eqref{SEE-minimization}, i.e., the negated episode reward;
(ii) the discounted episode cost $\sum_t\gamma^{t-1}c[t]$ with $c[t]$ given
in~\eqref{eq:cost}, which aggregates the stabilizability and state estimation error
residuals. To assess generalization, all
methods are evaluated on the training placements with fresh fading
realizations and on $20$ unseen placements, with
$5$ fading realizations per placement. Every method is run on identical test
episodes, so the reported differences are attributable to the policies rather
than to channel realizations.

\subsubsection{Convergence Behavior}
\label{subsec:reward}
\begin{figure}
    \centering
    \includegraphics[width=1\linewidth]{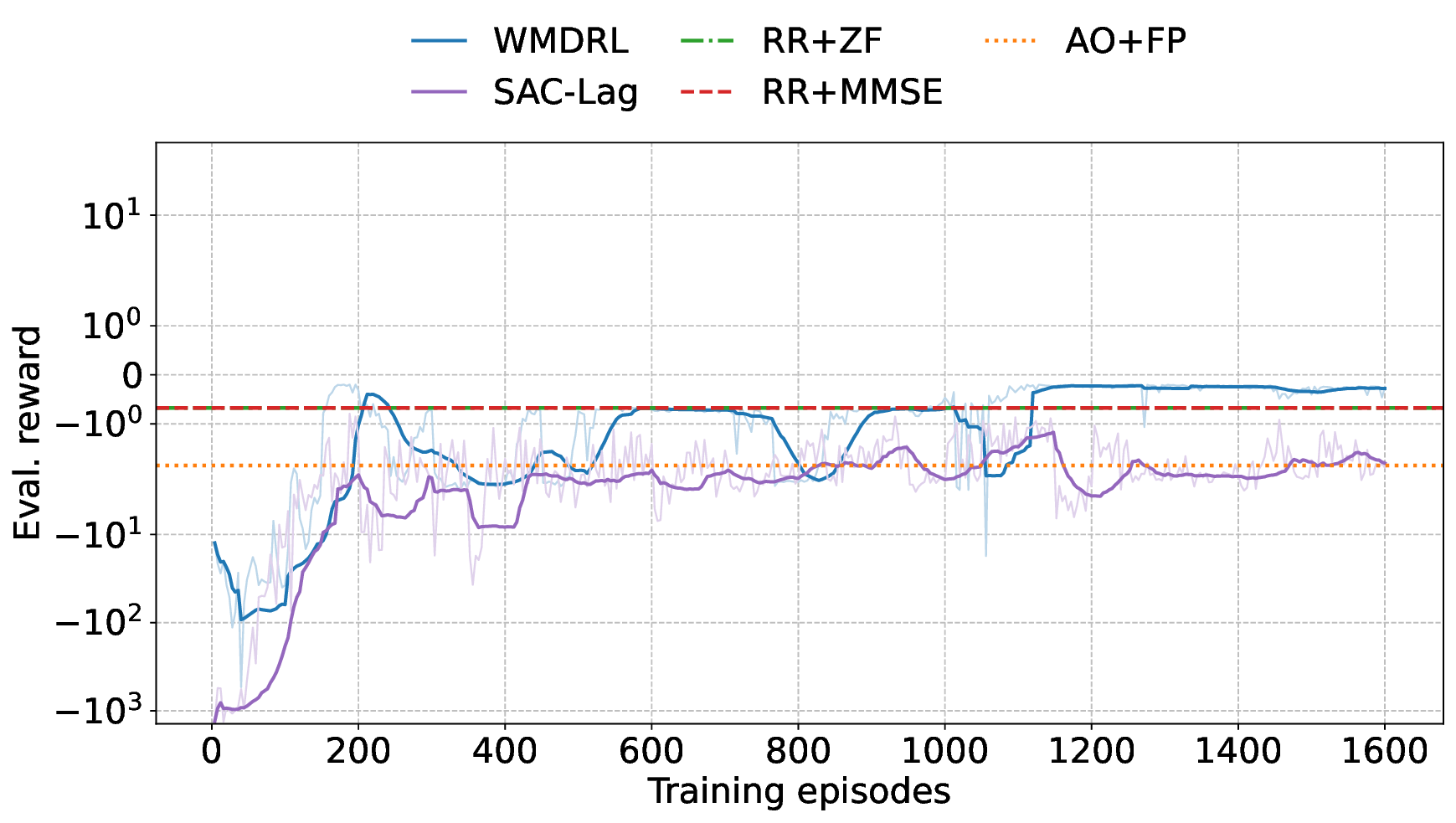}
    \caption{Evaluation reward versus training episodes for WMDRL and benchmark schemes.}
    \label{fig:rewar_LR}
\end{figure}

\begin{figure}
    \centering
    \includegraphics[width=1\linewidth]{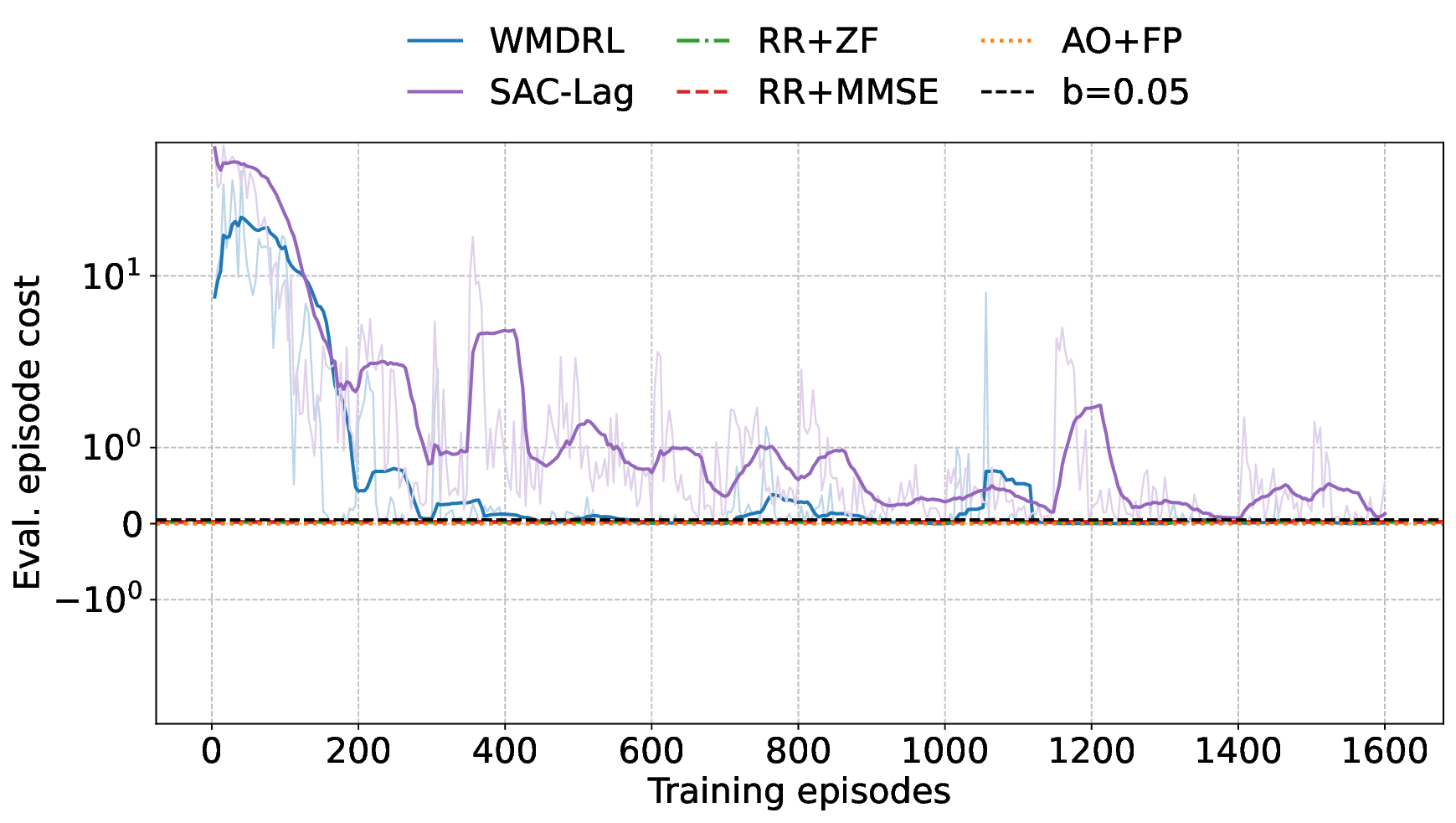}   
    \caption{Discounted episode cost versus training episodes for WMDRL and benchmark schemes.}
    \label{fig:cost_LR}
\end{figure}

Figs.~\ref{fig:rewar_LR} and~\ref{fig:cost_LR}
show the evaluation reward, defined as the negative
objective of $\mathcal{P}1$ in~\eqref{SEE-minimization},
and the discounted episode cost versus training episodes,
respectively. During the initial training phase, both
WMDRL and SAC-Lag exhibit low rewards and substantial
constraint violations. However, WMDRL improves rapidly,
reaching a reward close to $-0.5$ within approximately
$200$ episodes. Despite temporary performance
degradations associated with periodic sensor-placement
resampling, WMDRL progressively improves and stabilizes
at a reward of approximately $-0.25$ after $1120$
episodes. Similarly, its discounted episode cost
decreases significantly within the first $200$ episodes
and subsequently remains close to or below the prescribed
budget $b=0.05$, apart from occasional transient
violations. 
The WMDRL cost decreases from an early-training peak of approximately $20$ to $0.009$ after convergence, representing a reduction of more than three orders of magnitude. The final cost is $82\%$ below the prescribed budget $b=0.05$, indicating a substantial reduction in cumulative constraint violations.
In contrast, SAC-Lag exhibits slower
and more unstable convergence, with rewards fluctuating
around $-2$ and persistent cost violations throughout
training. These results illustrate the advantage of
world-model-based learning in handling the high-dimensional
hybrid action space and long-term AoI dynamics.
In particular, WMDRL achieves approximately six- to
seven-fold lower state estimation error than SAC-Lag while
providing substantially better constraint satisfaction.
Compared with AO+FP, which achieves a reward of
approximately $-1.85$ with negligible constraint
violations, WMDRL reduces the estimation error by
approximately $86\%$. Moreover, WMDRL outperforms
the RR+ZF and RR+MMSE benchmarks, which achieve
rewards of approximately $-0.48$ with costs close
to zero, corresponding to an estimation-error
reduction of approximately $48\%$. While these
fixed benchmarks rely on predefined round-robin
scheduling and analytical receive beamforming,
WMDRL adapts its scheduling, beamforming, and
power-allocation decisions through learned
latent dynamics and imagined rollouts, achieving
a more favorable balance between state estimation
accuracy and constraint satisfaction.

\subsubsection{Generalization Performance}
\begin{figure}
    \centering
    \includegraphics[width=1\linewidth]{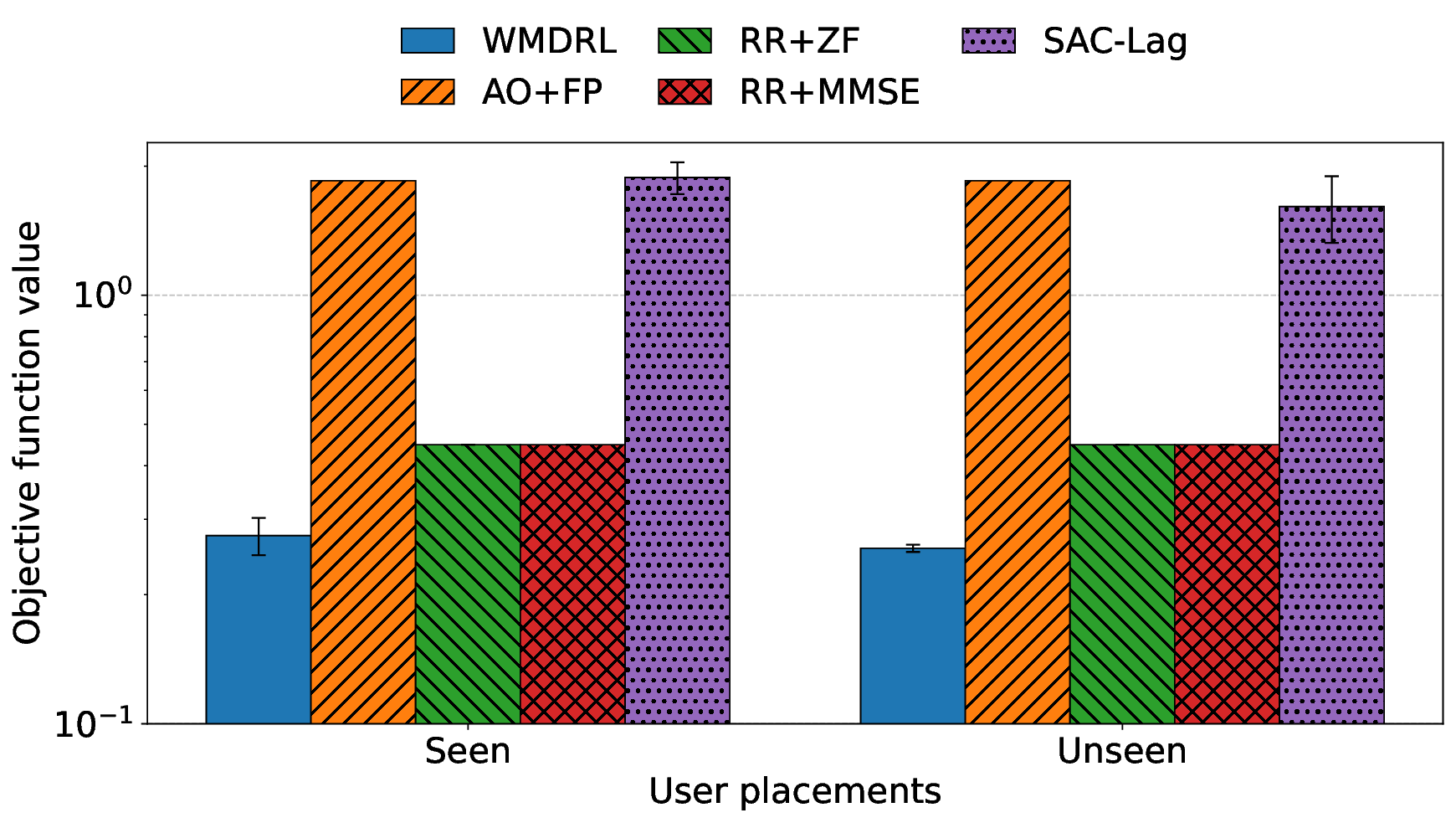}
    \caption{State estimation error values of WMDRL and benchmark schemes on seen and unseen sensor placements.}
    \label{fig:reward_unseen}
\end{figure}

\begin{figure}
    \centering
    \includegraphics[width=1\linewidth]{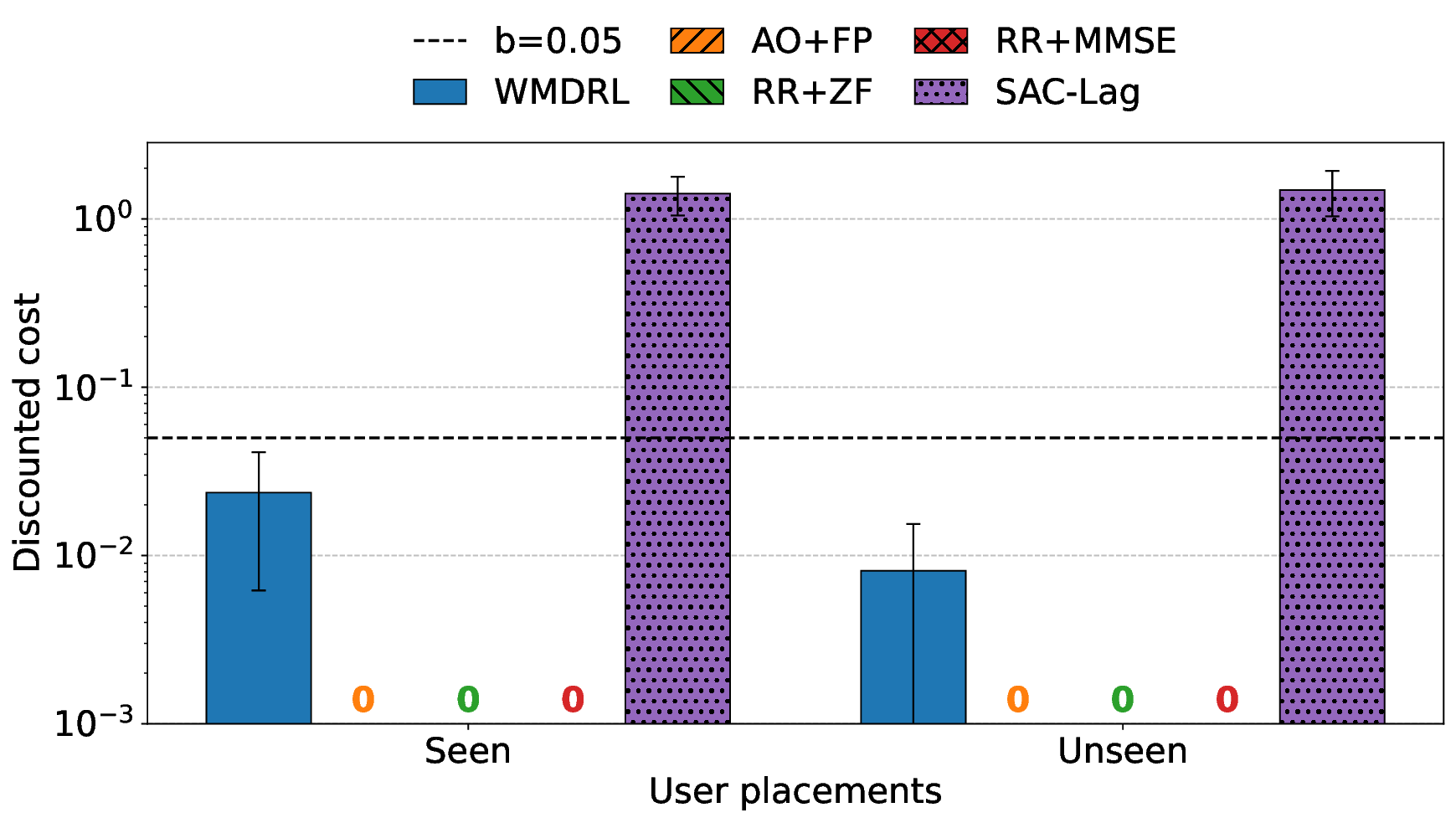}
    \caption{Discounted episode cost of WMDRL and benchmark schemes on seen and unseen sensor placements.}
    \label{fig:cost_unseen}
\end{figure}

Figs.~\ref{fig:reward_unseen} and~\ref{fig:cost_unseen}
compare the performance of the considered schemes on the
training and $20$ unseen sensor placements. WMDRL achieves
objective values of approximately $0.27$ and $0.25$ on the
seen and unseen placements, respectively, demonstrating
consistent state-estimation performance across different
network geometries. In both cases, WMDRL substantially
outperforms SAC-Lag and AO+FP and also achieves lower
state estimation error than the RR+ZF and RR+MMSE benchmarks.
Moreover, the discounted cost of WMDRL remains below the
prescribed budget $b=0.05$ for both seen and unseen
placements, indicating that the learned policy generalizes
while maintaining constraint satisfaction. In contrast,
SAC-Lag incurs substantially higher estimation error and
violates the cost budget by more than an order of magnitude
in both cases. Although AO+FP, RR+ZF, and RR+MMSE
achieve negligible constraint-violation costs, this is obtained
at the expense of higher state-estimation error than WMDRL.
Overall, the small performance variation between seen and
unseen placements demonstrates the ability of WMDRL to
generalize to previously unobserved sensor geometries without
retraining.

\subsubsection{Convergence of the World Model, Actor, and Critics}
\label{subsec:losses}
\begin{figure}[htbp]
    \centering
    \includegraphics[width=0.5\linewidth]{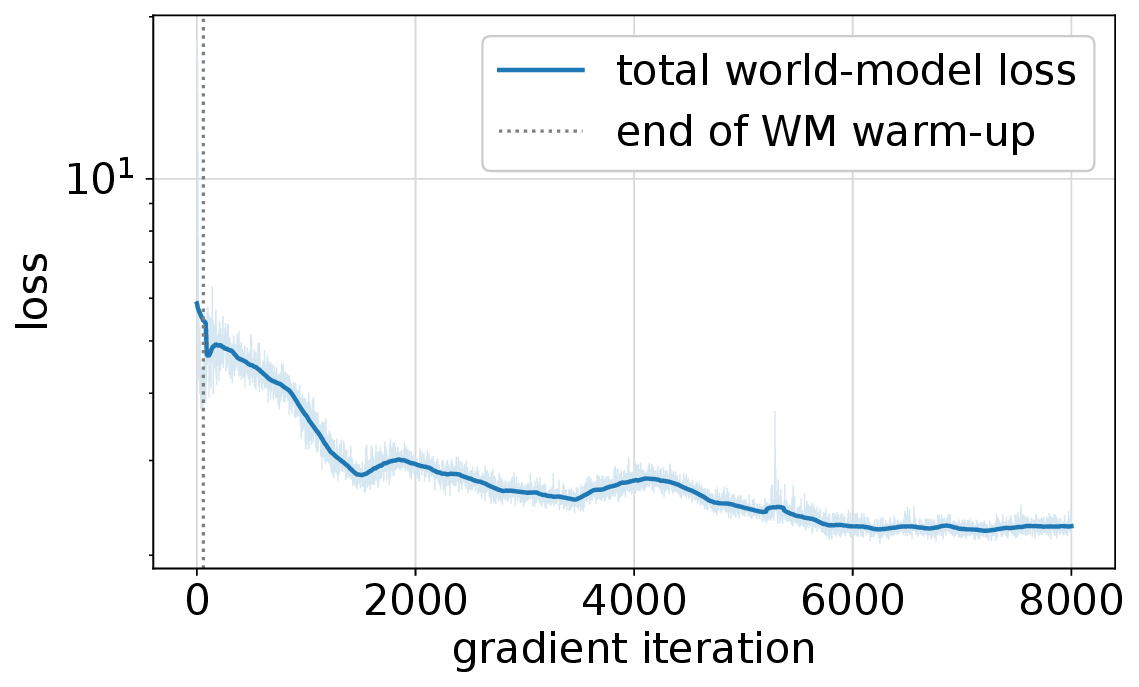}\hfill
    \includegraphics[width=0.5\linewidth]{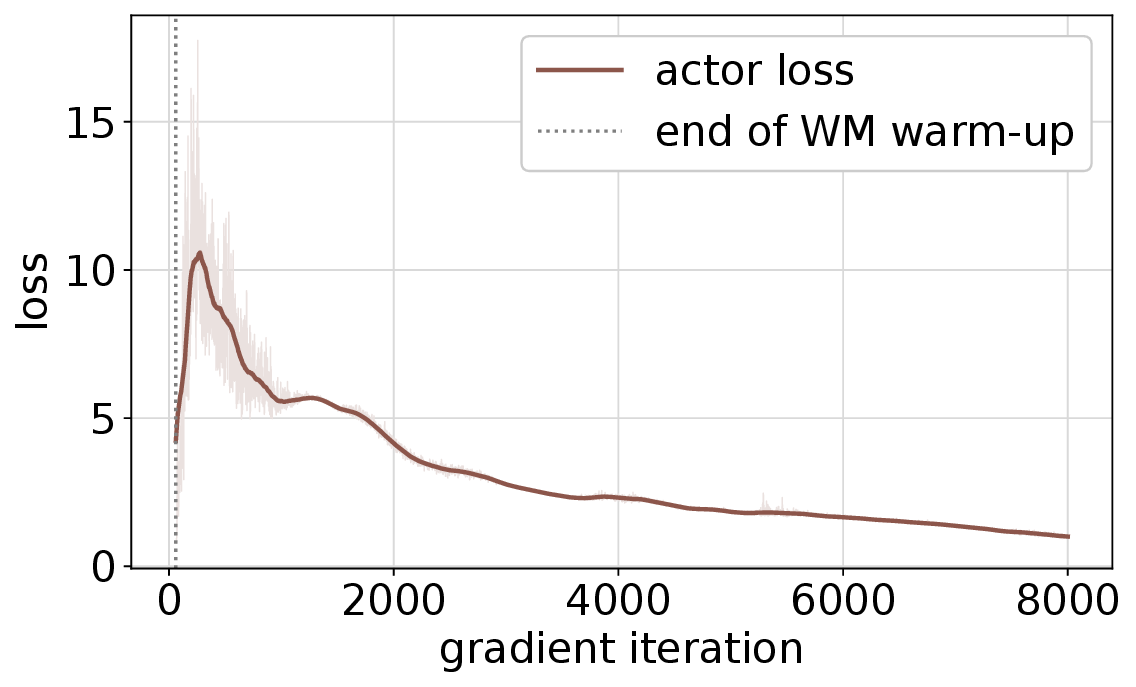}\\[1em]
    \includegraphics[width=0.5\linewidth]{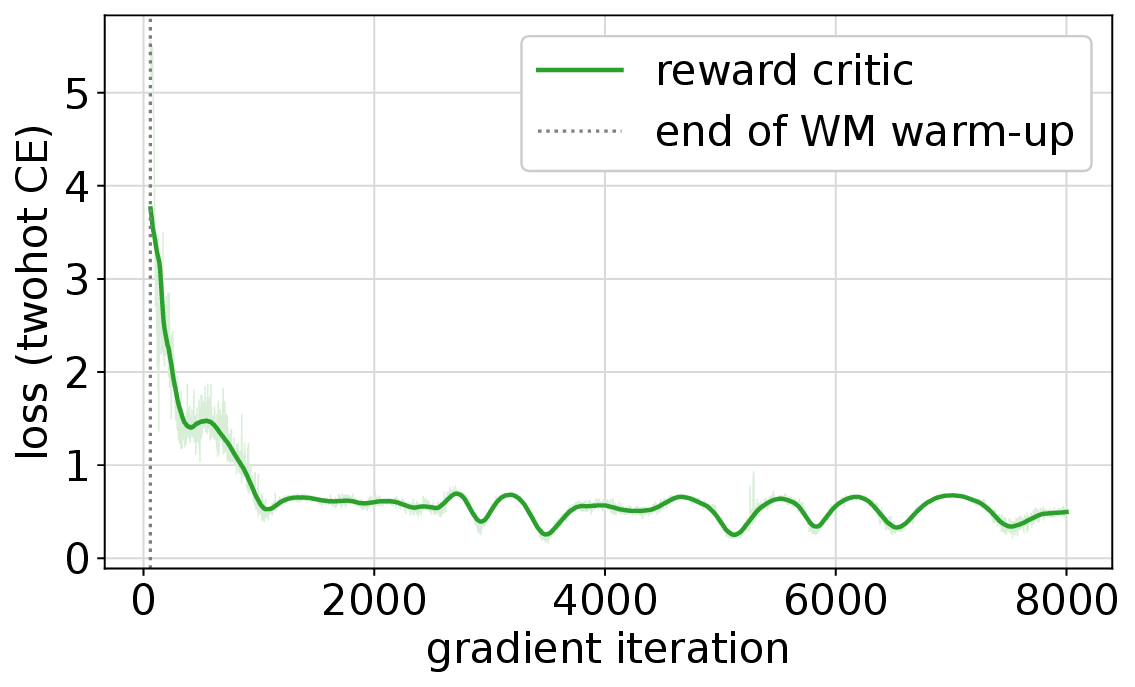}\hfill
    \includegraphics[width=0.5\linewidth]{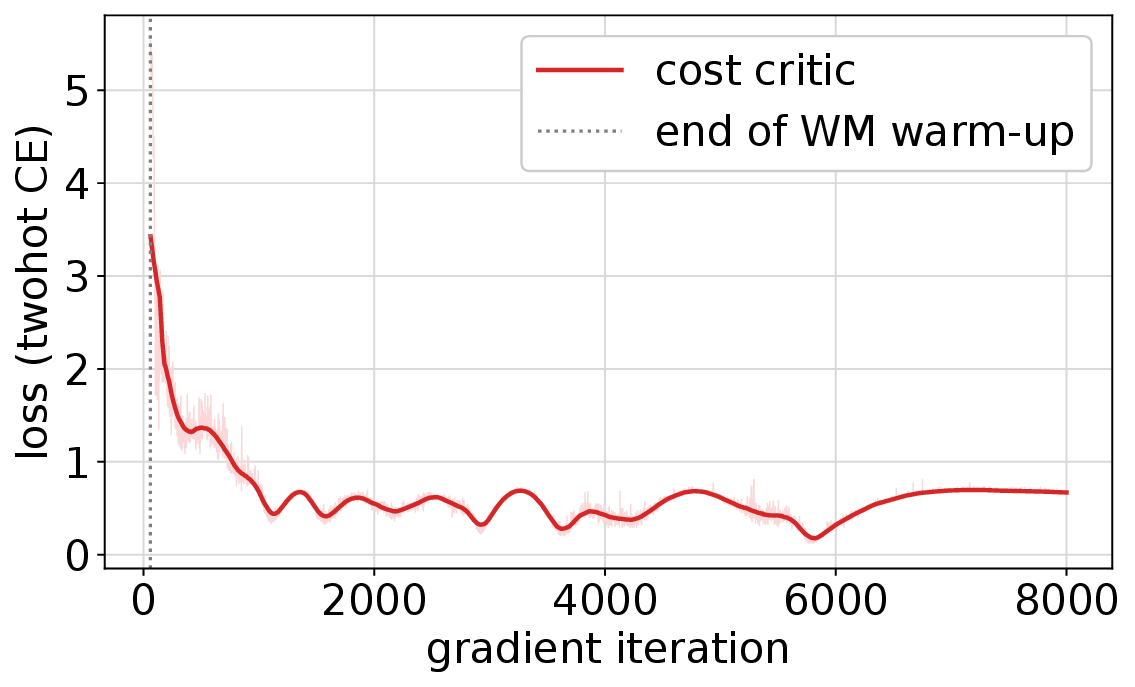}
    \caption{Training losses of WMDRL components.}
    \label{fig:bsrp_loss}
\end{figure}

Fig.~\ref{fig:bsrp_loss} illustrates the training losses of the world model,
the actor, and the reward and cost critics as functions of the gradient
iteration. The world-model loss decreases rapidly during the initial training
stage and then gradually stabilizes, indicating convergence of the learned
latent dynamics and the associated observation, reward, and cost prediction
models. Following the world-model warm-up period, the actor loss initially
increases as policy optimization over imagined trajectories is activated, and
then progressively decreases as the policy improves under the
augmented-Lagrangian objective. Similarly, the reward and cost critic losses
drop sharply during the early iterations and subsequently remain at relatively
low levels, with moderate fluctuations as the policy and the corresponding
$\mathrm{TD}(\lambda)$ targets continue to evolve. Overall, the stabilization
of all four loss functions indicates that the world model, actor, and critics
are jointly trained in a stable manner.

\subsubsection{Scalability With the Number of Control Loops}
\label{subsec:scalability}
\begin{figure}[htbp]
    \centering
    \includegraphics[width=0.95\linewidth]{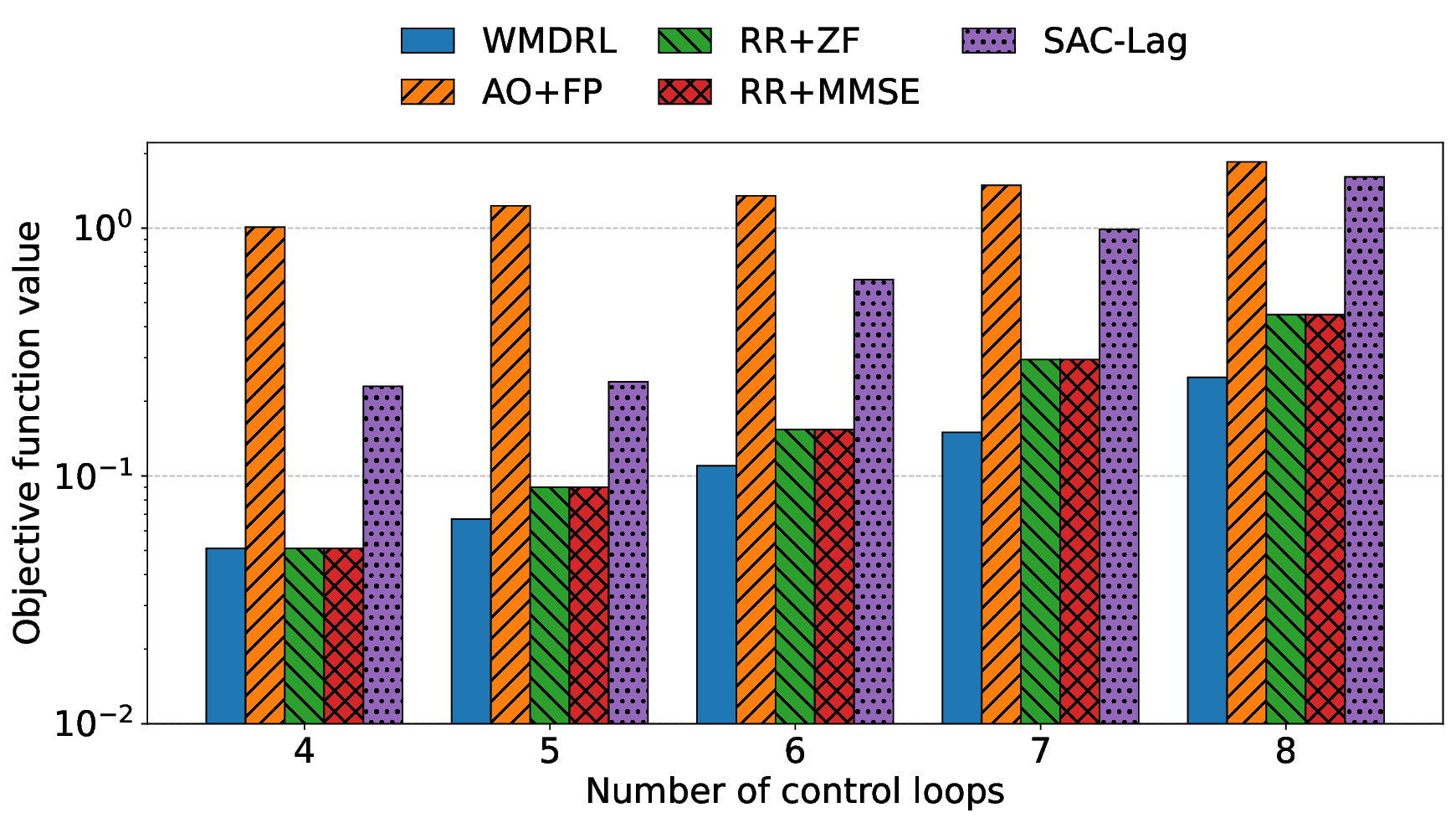}
    \caption{Objective value versus the number of control systems ($M=5$).}
    \label{fig:user_objective}
\end{figure}

\begin{figure}[htbp]
    \centering
    \includegraphics[width=0.95\linewidth]{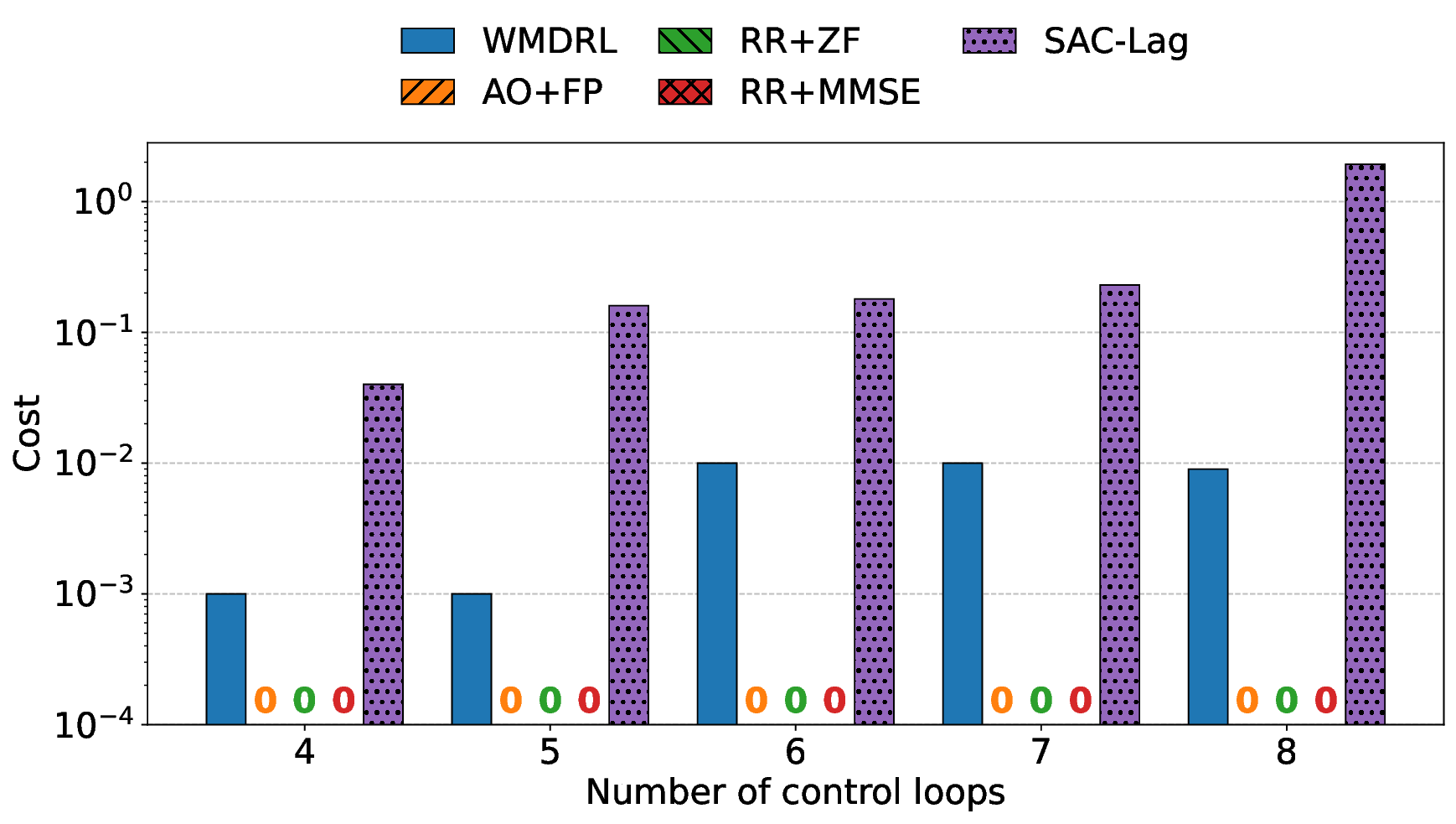}
    \caption{Discounted cost versus the number of control systems ($M=5$).}
    \label{fig:user_cost}
\end{figure}

Figs.~\ref{fig:user_objective} and~\ref{fig:user_cost}
illustrate the objective value and discounted cost, respectively,
as functions of the number of control systems $L$. As $L$
increases, the objective values of all schemes generally increase,
reflecting the stronger multi-user interference and higher AoI
caused by increased competition for the $M=5$ receive antennas.
WMDRL exhibits favorable scalability, with its objective increasing
from approximately $0.05$ at $L=4$ to $0.25$ at $L=8$.
In comparison, SAC-Lag degrades much more rapidly, increasing
from approximately $0.23$ to $1.6$, while AO+FP exhibits
consistently higher objective values across all considered system
sizes. The RR+ZF and RR+MMSE benchmarks achieve performance
comparable to WMDRL for small $L$, but their objective values
increase more rapidly as the number of control loops grows.
Consequently, the advantage of WMDRL becomes more pronounced
for larger systems, demonstrating the benefit of jointly adapting
the scheduling, beamforming, and power-allocation decisions through
world model-based long-term imagination.
Furthermore, WMDRL maintains a discounted cost below the
prescribed budget $b=0.05$ for all considered values of $L$,
with costs remaining on the order of $10^{-2}$ or lower.
In contrast, SAC-Lag violates the budget for $L\geq5$, and its
cost increases substantially with the number of control systems,
reaching approximately $1.8$ at $L=8$. AO+FP, RR+ZF, and
RR+MMSE incur negligible constraint-violation costs, but generally
at the expense of higher state-estimation error than WMDRL,
particularly as $L$ increases. Overall, these results indicate that
WMDRL provides a favorable balance between state estimation performance
and constraint satisfaction while scaling more effectively with the
number of control loops.

\subsubsection{Robustness to the Cell Radius}
\label{subsec:radius}
\begin{figure}[htbp]
    \centering
    \includegraphics[width=0.95\linewidth]{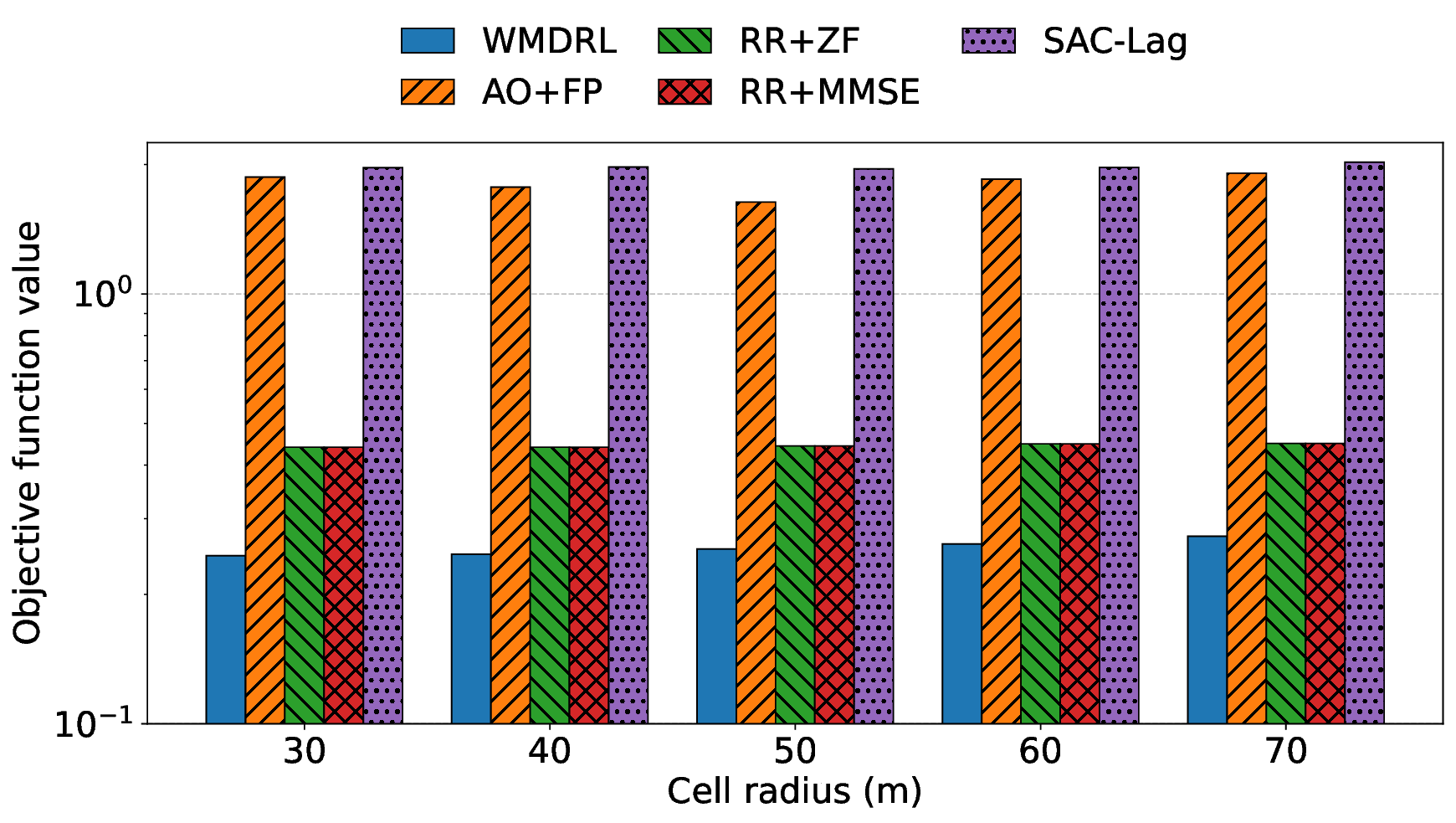}
   \caption{Objective value versus cell radius (learned policies trained at $60$~m).}
    \label{fig:radii_objective}
\end{figure}

\begin{figure}[htbp]
    \centering
    \includegraphics[width=0.95\linewidth]{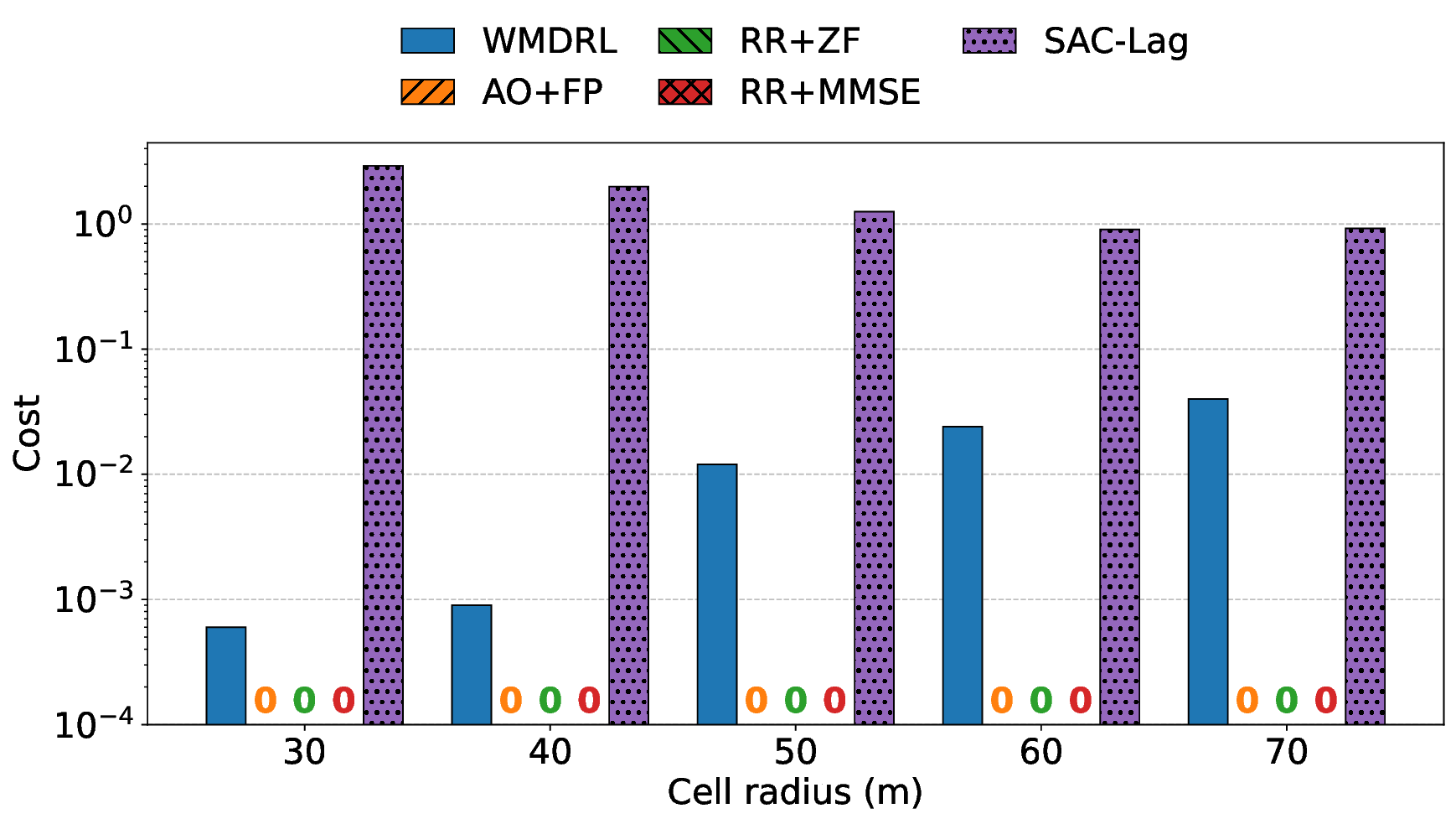}
    \caption{Discounted cost versus cell radius (learned policies trained at $60$~m).}
    \label{fig:radii_cost}
\end{figure}

Figs.~\ref{fig:radii_objective} and~\ref{fig:radii_cost}
evaluate the robustness of the considered schemes to changes in
the network geometry. The learned policies are trained with a
$60$~m cell radius and tested, without retraining, for cell radii
ranging from $30$ to $70$~m. WMDRL consistently achieves the
lowest objective values across all considered radii, with only
minor variations in state-estimation error. This behavior indicates
that the learned world model is able to capture the underlying
communication and control dynamics in a latent representation that
remains informative across substantially different sensor
geometries and channel conditions. In particular, rather than
overfitting to the geometry observed during training, the latent
dynamics preserve task-relevant structure that enables the policy
to maintain strong performance under previously unseen spatial
configurations. Regarding constraint satisfaction, the discounted cost of WMDRL
increases with the cell radius but remains below the prescribed
budget $b=0.05$ across all tested geometries. In contrast, SAC-Lag
consistently violates the budget, whereas AO+FP, RR+ZF, and
RR+MMSE achieve lower costs at the expense of higher
state-estimation error. These results further demonstrate that the
learned latent representation remains robust across different
network geometries without retraining.

\section{Conclusion}

This paper developed a WMDRL algorithm for long-term communication control co-design in
multi-loop WNCSs. By jointly optimizing sensor scheduling, receive
beamforming, and transmit-power allocation, the proposed method directly
targets AoI-dependent state estimation performance under communication and
control constraints. The learned world model captures the underlying
wireless control dynamics in a compact latent space and enables policy
optimization through imagined trajectories, thereby improving long-horizon
credit assignment while reducing reliance on direct environment interaction.
A structure-aware constraint handling mechanism further enforces
action-level feasibility by construction at the actor heads and incorporates trajectory-level
requirements through an augmented-Lagrangian formulation. Simulation results
show that WMDRL achieves substantially lower state estimation error than SAC-Lag
and conventional benchmarks while maintaining the prescribed safety budget.
Moreover, the learned latent representation generalizes effectively to
unseen sensor placements and varying cell radii without retraining. These results demonstrate the robustness,
scalability, and potential of world model-based learning for future
communication-constrained control systems.

 \balance
\bibliographystyle{IEEEtran}

\bibliography{Refs}

\end{document}